\documentclass[11pt,letterpaper]{article}
\usepackage[margin=1.06in,top=1.00in,bottom=1.02in,footskip=28pt]{geometry}
\usepackage[T1]{fontenc}
\usepackage{lmodern,amsmath,amssymb,amsthm,mathtools,microtype}
\usepackage{tikz,enumitem,booktabs,array}
\usetikzlibrary{arrows.meta,patterns}
\usepackage{caption}
\definecolor{ink}{RGB}{23,56,100}
\definecolor{sea}{RGB}{0,97,93}
\definecolor{ochre}{RGB}{163,76,21}
\usepackage[colorlinks=true,linkcolor=ink,citecolor=sea,urlcolor=ink]{hyperref}
\usepackage{bookmark}
\hypersetup{pdfauthor={Fernando Granha Jeronimo},
  pdftitle={An Exponential Lower Bound for Parity in QAC\textasciicircum 0}}
\newtheorem{theorem}{Theorem}[section]
\newtheorem{lemma}[theorem]{Lemma}
\newtheorem{proposition}[theorem]{Proposition}
\newtheorem{corollary}[theorem]{Corollary}
\theoremstyle{definition}

\numberwithin{equation}{section}
\newcommand{\QAC}{\mathsf{QAC}}
\newcommand{\Pin}{\Pi^{\mathrm{in}}}
\newcommand{\Pout}{\Pi^{\mathrm{out}}}
\newcommand{\AC}{\mathsf{AC}}
\newcommand{\Par}{\mathsf{Parity}}
\newcommand{\id}{I}
\newcommand{\ii}{\mathrm{i}}
\newcommand{\Tr}{\operatorname{Tr}}
\newcommand{\wt}{\operatorname{wt}}
\newcommand{\ran}{\operatorname{ran}}
\newcommand{\bin}{\operatorname{bin}}
\newcommand{\E}{\mathbb{E}}
\newcommand{\R}{\mathbb{R}}
\newcommand{\C}{\mathbb{C}}
\newcommand{\eps}{\varepsilon}
\newcommand{\ket}[1]{\lvert #1\rangle}
\newcommand{\bra}[1]{\langle #1\rvert}
\newcommand{\proj}[1]{\ket{#1}\!\bra{#1}}
\newcommand{\norm}[1]{\lVert #1\rVert}

\newcommand{\Lag}{\mathcal L}
\newcommand{\loc}{\Lambda}
\newcommand{\Xop}{\Xi}
\newcommand{\cless}[2]{\binom{#1}{<#2}}
\newcommand{\arxiv}[1]{\href{https://arxiv.org/abs/#1}{arXiv:#1}}
\setlist[itemize]{leftmargin=1.6em,itemsep=3pt,topsep=5pt}
\allowdisplaybreaks[1]
\title{An Exponential Lower Bound for Parity in $\QAC^0$}
\author{Fernando Granha Jeronimo\thanks{University of Illinois Urbana-Champaign. Email: \texttt{granha@illinois.edu}}}
\date{}

\begin{document}
\hypersetup{pageanchor=false}
\maketitle
\thispagestyle{empty}
\begin{abstract}
We prove an exponential lower bound for parity against constant-depth
quantum circuits. For every fixed depth $d$, computing the parity
of $n$ bits with constant advantage on uniformly random inputs requires
$\exp(\Omega(n^{\alpha_d}))$ unbounded-arity Toffoli gates, for some $\alpha_d > 0$.
The circuit may use an arbitrarily large
(input-independent) quantum advice state, possibly mixed and entangled.

More generally, we establish a quantum analogue of the
Linial--Mansour--Nisan theorem, showing that the Fourier and Pauli
spectra of single-output circuits concentrate at degree polylogarithmic
in the number of gates. 

Our proof introduces a \emph{two-sided moment method} for
product-projection localization. We encode a quantum circuit and its
inverse in a single bivariate polynomial. Removing a layer from either
end of the circuit gives complementary bounds on its coefficients.
Even together, these bounds leave the coefficients near the diagonal
uncontrolled.
We overcome this obstacle through a new complex-analytic argument that
exploits the finite degree of the polynomial.
\end{abstract}
\clearpage
\hypersetup{pageanchor=true}
\pagenumbering{roman}
\tableofcontents
\clearpage
\pagenumbering{arabic}

\section{Introduction}

A single (unbounded-arity) Toffoli gate computes the conjunction of $n$
bits on a target initialized to $\ket0$. Their sum modulo two is another matter.
Whether constant-depth quantum circuits can compute it
is the quantum counterpart of the parity problem for $\AC^0$, and it
goes back to Moore~\cite{Moore}, who asked whether $\QAC^0$ can
implement the coherent fanout map
$\ket{b,x}\mapsto\ket{b,x\oplus(b,\ldots,b)}$.
His circuits have constant depth, arbitrary one-qubit gates, unbounded-arity
Toffoli gates and polynomially many ancillas that start and end in $\ket0$.
Fanout is closely tied to parity, since Hadamard conjugation turns it
into a parity gate, and an exact circuit for parity also gives such a
gate by computing, copying the answer with a CNOT and uncomputing.

Classically, Furst, Saxe, and Sipser~\cite{FSS} and, independently,
Ajtai~\cite{Ajt} showed that $\AC^0$ cannot compute parity.
Yao~\cite{Yao} made the bound exponential, and H{\aa}stad's switching
lemma~\cite{Hastad} gave the right answer. Linial, Mansour, and
Nisan~\cite{LMN} then explained these bounds through the Fourier
spectrum: functions in $\AC^0$ live at polylogarithmic degree, and
parity lives at the top.

OpenAI~\cite{OAI,OAIb} gave two independent proofs that at any fixed
depth, $\QAC$ circuits with polynomially many zero-initialized ancillas
cannot compute parity. We build on the \emph{product-projection
localization} theorem of the first proof~\cite[Theorem~2]{OAI},
described in Section~\ref{sec:intro-loc}. One consequence~\cite[Corollary~9]{OAI}
is that for a circuit on $N$ qubits and any fixed $\delta>0$, the
output probability has negligible
Fourier weight above degree $N^\delta$. Since parity with constant
advantage needs a Fourier coefficient of constant size on all $n$
inputs, the cutoff $N^\delta$ forces superpolynomial width. A cutoff at
$(\log N)^b$ would force $N\ge\exp(\Omega(n^{1/b}))$ but, as explained
in~\cite[Section~8.1]{GMV}, the argument fixes $\delta$ before taking
$N$ large and does not yield one.

\begin{center}
\itshape How many gates does a constant-depth quantum circuit need\\
in order to compute parity?
\end{center}

We prove a lower bound that is exponential in a power of $n$. Our
Fourier cutoff is polylogarithmic, and it depends only on the number of
gates. This matters because we allow arbitrary quantum advice, so the
number of qubits is not a meaningful resource.

In the classical analogy, OpenAI's theorem is the first step. This
paper takes the next one, with an exponential lower bound and the
Fourier concentration behind it. 

\subsection{Parity}

A $\QAC$ circuit receives $\ket{x}$ and an input-independent advice
state that may be mixed and entangled. Each layer consists of
unbounded-arity Toffoli gates on disjoint sets of qubits, with arbitrary
one-qubit gates before and after the layer. The circuit measures one
qubit in the computational basis and discards the rest. The depth $d$
counts layers and the size $G$ counts Toffoli gates. One-qubit gates
are free. Our bounds are stated in terms of $\ell(s)=\log(2+s)$, with
natural logarithms throughout, and of exponents $q_j$ that roughly
double with each layer,
\begin{equation}\label{eq:q}
 q_0=0,\qquad q_1=1,\qquad q_{j+1}=2q_j+9\quad(j\ge1).
\end{equation}
Thus $q_j=10\cdot2^{j-1}-9$ for $j\ge1$.

\begin{theorem}[Parity]\label{thm:parity}
For every $d\ge1$ there is a constant $c_d>0$ such that every $\QAC$
circuit of depth at most $d$ with $G$ Toffoli gates and arbitrary
advice satisfies, for uniform $x\in\{0,1\}^n$,
\begin{equation}\label{eq:parity}
 \Pr\bigl[\text{the output equals }\Par_n(x)\bigr]\ \le\
 \frac12+\exp\!\left(-\frac{c_d\,n}{\ell(G)^{q_{d-1}}}\right).
\end{equation}
Here $\Par_n(x)=x_1\oplus\cdots\oplus x_n$, and $q_{d-1}$ is given
by \eqref{eq:q}.
\end{theorem}

\begin{corollary}[Gate lower bound]\label{cor:gates}
Let $d\ge2$ and $0<\eta\le1/2$. A $\QAC$ circuit of depth at most $d$
with arbitrary advice that outputs $\Par_n(x)$ with probability at
least $1/2+\eta$ for uniform $x\in\{0,1\}^n$ has at least
\[
 \exp\!\Bigl(\bigl(c_d\,n/\log(1/\eta)\bigr)^{1/q_{d-1}}\Bigr)-2
\]
Toffoli gates. For fixed $\eta$ this is
$\exp(\Omega_{d,\eta}(n^{1/q_{d-1}}))$, where
$q_{d-1}=10\cdot 2^{d-2}-9$.
\end{corollary}

The bound \eqref{eq:parity} is on average-case correlation, so it also
covers worst-case bounded error. At depth three
Corollary~\ref{cor:gates} gives $\exp(\Omega_\eta(n^{1/11}))$ gates,
even with entangled advice, and in general the power of $n$ decreases
exponentially with $d$. The index is $d-1$ rather than $d$ because at
most one gate in the last layer touches the measured qubit. At depths
one and two the gate count plays no role at all, since the advantage is
$e^{-\Omega(n)}$ no matter how many gates are used
(Proposition~\ref{prop:depth2}).

For fixed $d\ge2$, a depth-$d$ $\AC^0$ circuit needs size
$\exp(\Omega_d(n^{1/(d-1)}))$ to compute parity~\cite{Hastad}. For
size $m\ge2$, the Fourier weight at levels $\ge k$ of its
$\{\pm1\}$-valued output is at most
$2\cdot 2^{-\Omega_d(k/(\log m)^{d-1})}$~\cite[Theorem~1]{Tal}.
Both bounds are tight.
Where these theorems have
$d-1$ we have $q_{d-1}$, which is exponential in $d$. On the other
side, Rosenthal~\cite{Ros} constructed bounded-error circuits of size
$\exp(n^{O(1/d)}\log n)$ for sufficiently large constant $d$, and Grier,
Morris, and Wu~\cite{GMW} gave exponential-size constant-depth circuits
for exact parity. A lower bound with a power of order $1/d$ would match
these constructions, and obtaining one remains open.

The proof of Theorem~\ref{thm:parity} is uniform enough in the depth
to give a depth lower bound.

\begin{theorem}[Depth with quasi-polynomially many gates]\label{thm:depth}
Fix $\beta\ge1$ and $0<\eta\le1/2$. For $n\ge3$, a $\QAC$ circuit with
$G\le\exp(\beta(\log n)^\beta)$ Toffoli gates and arbitrary advice
that outputs
$\Par_n(x)$ with probability at least $1/2+\eta$ for uniform
$x\in\{0,1\}^n$ has depth
\[
 d\ \ge\ \log_2\log n-\log_2\log\log n-O_{\beta,\eta}(1).
\]
\end{theorem}

This covers every polynomial number of gates, where Gretta and
Joshi~\cite{GJ} had obtained $\Omega(\log\log\log n)$ with the same
kind of advice. In the other direction, a tree of the exact parity
circuits of~\cite{GMW} on $\lceil\log_2 n\rceil$ bits each has
polynomially many gates and depth $O(\log n/\log\log n)$, so an
exponential gap remains. Theorem~\ref{thm:depth} is a special case of a
size--depth tradeoff (Proposition~\ref{prop:tradeoff}), and both
theorems are proved in Section~\ref{sec:fourier}.

\subsection{The localization theorem}\label{sec:intro-loc}

Both parity bounds follow from product-projection localization.
For fixed depth we use the gate-count bound below. For growing depth
we use the width bound of Theorem~\ref{thm:width}, which is uniform
in the depth. Both bounds hold in a model more general than $\QAC$,
defined formally in Section~\ref{sec:prelim}.

Let $U$ be a unitary circuit on $N$ sites, each a finite-dimensional
Hilbert space. On every site $i$ fix two orthogonal projections, the
\emph{input test} $\Pin_i$ and the \emph{output test} $\Pout_i$. A
test equal to the identity imposes no constraint. The two projections
on a site need not commute or have orthogonal ranges. The numbers of
failed tests are the operators
\begin{equation}\label{eq:counts}
 M=\sum_{i=1}^N(\id-\Pin_i)_i,\qquad
 D=\sum_{i=1}^N(\id-\Pout_i)_i,\qquad
 K=U^\dagger D U ,
\end{equation}
where $(X)_i$ denotes the operator $X$ acting on site $i$. Write
$M_{=j}$ and $M_{\ge r}$ for the spectral projections of $M$ onto the
eigenvalue $j$ and onto the eigenvalues at least $r$, and $M_0$ and
$K_0$ for the projections onto the kernels of $M$ and $K$. Thus
$M_0=\bigotimes_i\Pin_i$ and
$K_0=U^\dagger\bigl(\bigotimes_i\Pout_i\bigr)U$, and the range of
$M_{\ge r}$ consists of the
states with at least $r$ failed input tests. We bound the operator
norm $\norm{M_{\ge r}K_0M_0}$. When $M_0\ne0$, its square is the
largest probability, over states in $\ran M_0$, of passing the output
test after the circuit and then observing at least $r$ failed input
tests after undoing the circuit. Note that this is a joint probability rather than a conditional
one: passing the output test is part of the event.

A layer of the circuit consists of gates on disjoint sets $S$ of
sites, each of the form
\begin{equation}\label{eq:phase}
 \id+(e^{\ii\theta}-1)\bigotimes_{i\in S}R_i ,
\end{equation}
where the $R_i$ are orthogonal projections of arbitrary ranks.
Arbitrary one-site unitaries may be applied before and after every
layer. The depth is the number of layers, and $G$ is the number of
gates of the form \eqref{eq:phase}. A Toffoli gate has $\theta=\pi$,
controls projected onto $\ket{1}$, and target projected onto
$\ket{-}=(\ket0-\ket1)/\sqrt2$. This form extends Rosenthal's
reflection normal form~\cite[Proposition~2.1]{Ros}. For arbitrary
phases on qubits see also~\cite[Eq.~(14)]{PFGT}. The form is closed
under inverses, and it lets us merge sites and attach reference
systems (Section~\ref{sec:prelim}).

\begin{theorem}[Localization in terms of gate count]\label{thm:gate}
For each $d\ge0$ there is a constant $\kappa_d>0$ such that for every
circuit $U$ of depth at most $d$ with $G$ gates of the form
\eqref{eq:phase}, all tests $\Pin_i$ and $\Pout_i$, and every integer
$r\ge1$,
\begin{equation}\label{eq:gate}
 \norm{M_{\ge r}K_0M_0}\le
 \exp\!\left(-\frac{\kappa_d r}{\ell(G)^{q_d}}\right).
\end{equation}
The constant depends only on $d$. It does not depend on the number of
sites, on their dimensions, or on the ranks of the projections.
\end{theorem}

Counting gates rather than sites matters already for a single very
wide gate, where a bound in terms of the number of sites degrades with
the width. The proofs of
Theorems~\ref{thm:parity} and~\ref{thm:depth} use the gates only through
the form \eqref{eq:phase}, so those theorems also hold for circuits of
such gates on qubits.

Gretta and Joshi~\cite{GJ} conjectured a bound of this shape for $\QAC$
circuits and called it the weaker quantum LMN conjecture.
Theorem~\ref{thm:gate} proves it with a shift in the logarithm
needed only for circuits with at most two gates
(Corollary~\ref{cor:gj}). Their stronger conjecture asks for an
exponent linear in $d$. Ours grows exponentially, because each
inductive step squares the decay length (see~\eqref{eq:width}).

\subsection{Further consequences}

Table~\ref{tab:compare} compares our bounds with selected earlier
results. For one-qubit outputs, our Fourier and Pauli cutoffs depend
polylogarithmically on the gate count.

\begin{table}[t]
\centering\small
\setlength{\tabcolsep}{4pt}
\renewcommand{\arraystretch}{1.18}
\newcommand{\grp}[1]{\multicolumn{5}{@{}l}{\textbf{#1}}\\}
\newcommand{\tn}[1]{\textsuperscript{\,\textit{#1}}}
\begin{tabular*}{\textwidth}{@{\extracolsep{\fill}}
   >{\raggedright\arraybackslash}p{0.22\textwidth}llll@{}}
\toprule
 & \multicolumn{2}{l}{Selected earlier bounds}
 & \multicolumn{2}{l}{This paper}\\
\cmidrule{2-3}\cmidrule{4-5}
 & Bound & Source & Bound & Result\\
\midrule
\grp{Parity with constant advantage}
Gates, at depth $d\ge3$
 & $n^{(\log n)^{\delta_d}}$
 & \cite{GJ}\tn{a}
 & $\exp\bigl(\Omega_d(n^{1/q_{d-1}})\bigr)$
 & Cor.~\ref{cor:gates}\\
Depth, with $\operatorname{poly}(n)$ gates\tn{b}
 & $\Omega(\log\log\log n)$
 & \cite[Cor.~1.1]{GJ}
 & $(1-o(1))\log_2\log n$
 & Thm.~\ref{thm:depth}\\
Qubits, at depth $d$ with indexing gates
 & $n^{(\log n)^{\delta_d}}$
 & \cite[Thm.~7.1]{GJ}\tn{a}
 & $\exp\bigl(\Omega_d(n^{1/(q_{d-1}+1)})\bigr)$
 & Prop.~\ref{prop:qram}\\
\addlinespace[5pt]
\grp{One-qubit output at depth $d$}
Fourier and Pauli weight at levels $\ge k$
 & $\le e^{-N^{s}}$ if $k\ge N^{t}$
 & \cite[\S7.2]{GMV}\tn{c}
 & $\le e^{-c_dk/\ell(G)^{q_{d-1}}}$
 & Thm.~\ref{thm:pauli}\\
Examples and time for learning\tn{c}
 & $2^{O(n^{\delta})}$
 & \cite[Prop.~7.5]{GMV}
 & $2^{O((\log n)^{q_{d-1}+2})}$
 & Cor.~\ref{cor:learn}\\
\addlinespace[5pt]
\grp{Dicke states from product inputs at depth $d$}
Weights $k\le n/2$ that cannot be prepared\tn{d}
 & $k\ge n^{\delta}$
 & \cite[\S7.3]{GMV}
 & $k\ge(\log n)^{\omega(1)}$
 & Thm.~\ref{thm:dicke}\\
\bottomrule
\end{tabular*}

\vspace{4pt}
\begin{minipage}{\textwidth}\footnotesize\raggedright
\tn{a}\,The earlier gate and indexing bounds, for some $\delta_d>0$,
follow from~\cite[Theorems~2.3, 6.3, 7.1 and Lemma~4.2]{GJ}.
Both gate bounds allow arbitrary advice. The bound in~\cite{OAI} concerns width.
Without indexing, circuits of depth at most two cannot achieve fixed
advantage for large $n$, regardless of size (Proposition~\ref{prop:depth2}).\par
\tn{b}\,Both bounds allow arbitrary advice. Theorem~\ref{thm:depth}
gives $\log_2\log n-\log_2\log\log n-O(1)$, also for
quasi-polynomially many gates.\par
\tn{c}\,The earlier tails~\cite[Corollary~7.2 and Proposition~7.3]{GMV}
and learner assume zero-initialized ancillas. Both learners estimate
the output probability to mean squared error $1/\operatorname{poly}(n)$
at fixed confidence. The earlier learner assumes polynomial width.
Ours allows polynomially many gates and arbitrary advice.\par
\tn{d}\,The earlier bound assumes polynomial width. Ours assumes
polynomially many gates. Exact preparation at polylogarithmic
weight~\cite[Corollary~1.2]{Dicke} allows depth to depend on the
polylogarithmic exponent.
\end{minipage}
\caption{Selected consequences of earlier localization theorems,
and the bounds of this paper. Pauli weight refers to the effective
measurement on the input. Here $n$ counts input bits or, for Dicke states,
designated output qubits. We write $N$ for the number of qubits and $G$
for the number of gates. The sequence $q_j$ is given by~\eqref{eq:q}.
Each depth $d\ge1$ in the table is fixed, and
$\delta>0$ and $0<s<t<1$ are arbitrary fixed constants.}
\label{tab:compare}
\end{table}

\paragraph{Fourier and Pauli concentration.}
The parity bound is the top coefficient of a statement about the whole
spectrum. If $p(x)$ is the probability of output
one and $\widehat p(S)$ denotes its uniform Fourier coefficient, then
\begin{equation}\label{eq:introfourier}
 \sum_{|S|\ge k}|\widehat p(S)|^2
 \le \exp\!\left(-\frac{c_d k}{\ell(G)^{q_{d-1}}}\right)
 \qquad(k\ge1,\ d\ge1).
\end{equation}
This is our analogue of the Linial--Mansour--Nisan theorem. The same
bound holds for the Pauli spectrum of the induced measurement
(Theorem~\ref{thm:pauli}). At $k=n$, the norm estimate~\eqref{eq:normtail}
in its proof gives Theorem~\ref{thm:parity} before squaring.

Nadimpalli et al.~\cite{NPVY} conjectured a Pauli tail of the form
$\operatorname{poly}(G+1)\,2^{-\Omega(k^{1/d})}$ for the Choi matrix
of a one-output channel with polynomially many ancillas,
and~\cite[Open Problem~8.1]{GMV} asks whether localization can
establish it. Our bound gives this exponent for $d=1,2$ and a smaller
one for $d\ge3$ (Section~\ref{sec:fourier}).

\paragraph{Learning, Dicke states and coherent indexing.}
The remaining rows of Table~\ref{tab:compare} follow by adapting known
arguments. As in the classical case, the low-degree algorithm
of~\cite{LMN} turns \eqref{eq:introfourier} into a learner for $p$ from
random examples (Corollary~\ref{cor:learn}). For Dicke states,
Theorem~\ref{thm:dicke} shows that a fixed-depth circuit with polynomially
many gates applied to a product state has fidelity $o(1)$ whenever
$\min(k,n-k)$ grows faster than every power of $\log n$. Since weights
up to any fixed power of $\log n$ can be prepared exactly in constant
depth~\cite{Dicke}, this settles the threshold for
$\QAC^0$~\cite[Open Problem~8.2]{GMV}. Finally, the width bound extends
to layers that may also read an addressed data bit coherently
(Proposition~\ref{prop:qram}).

\subsection{Relation to prior work}\label{sec:prior}

Earlier lower bounds restrict either the ancillas or the depth.
Fang et al.~\cite{FFGHZ} obtained early bounds under ancilla
restrictions. Nadimpalli et al.~\cite{NPVY} developed the Pauli
spectrum approach and proved concentration with few ancillas, and
Anshu et al.~\cite{ADOY} and Dong, Ou, and Yao~\cite{DOY} obtained
superlinear ancilla bounds. Gretta, Gupta, and Joshi~\cite[Theorem~1.1
and Corollary~1.2]{GGJ} related the qualitative parity problem to
Fourier concentration. With polynomially many zero-initialized
ancillas, even inverse-polynomial average correlation with parity
yields exact fanout in constant depth~\cite[Corollary~4.5]{GGJ}.

Several results concern small depth with unboundedly many ancillas.
Rosenthal~\cite{Ros} bounded the fidelity with which depth-two circuits
implement the parity unitary, and proved a similar bound at any depth
when not too many multi-qubit gates touch the input wires. Pad\'e,
Fenner, Grier, and Thierauf~\cite[Definition~2.7 and Theorem~6.1]{PFGT}
ruled out exact depth-two parity on more than three input bits with a
separate target initialized to $\ket0$. Their Remarks~6.10 and~6.11
treat certain partially separable ancilla states and arbitrary gate
phases, respectively. Joshi et al.~\cite{JTVW} ruled out exact parity at
depth three and bounded the depth-two parity correlation by
$e^{-\Omega(\sqrt n)}$. For product-initialized ancillas,
Kintali~\cite[Theorems~1--2]{KinSep} obtained a size-independent
$e^{-\Omega(n)}$ bound on parity correlation at depth three and an
exponential gate lower bound for exact parity at depth four. His
Theorem~11 also implies exponential decay at depth two with arbitrary
advice (see Proposition~\ref{prop:depth2}).

Our proof builds on several ideas from this line of work. The
localization framework, in which $\norm{M_{\ge r}K_0M_0}$ is bounded
by induction on the depth, is due to OpenAI~\cite{OAI}. The direct
removal of a layer follows Gao, Ji, and Liu~\cite{GJL} and
Kintali~\cite[Lemma~3]{Kin}. Sun and Wang~\cite[Remark~3.2]{SW} and
Grier, Morris, and Vasconcelos~\cite[Proposition~7.8]{GMV} observed
that localization rules out parity even with polynomially many advice
qubits. Gretta and Joshi~\cite[Theorem~2.3 and Corollary~1.1]{GJ}
used exact ancilla compression to obtain their depth lower bound
with arbitrarily large quantum advice. We use their
grouping of sites by gate incidence, and we subdivide the groups at
random to preserve the failure threshold even on the sites where we
measure the tail. The reduction of Pauli tails to localization through
Bell pairs, and the test of a symmetric state against product states,
are taken from Grier, Morris, and
Vasconcelos~\cite[Propositions~7.3--7.4]{GMV}.

\section{Proof overview}\label{sec:idea}

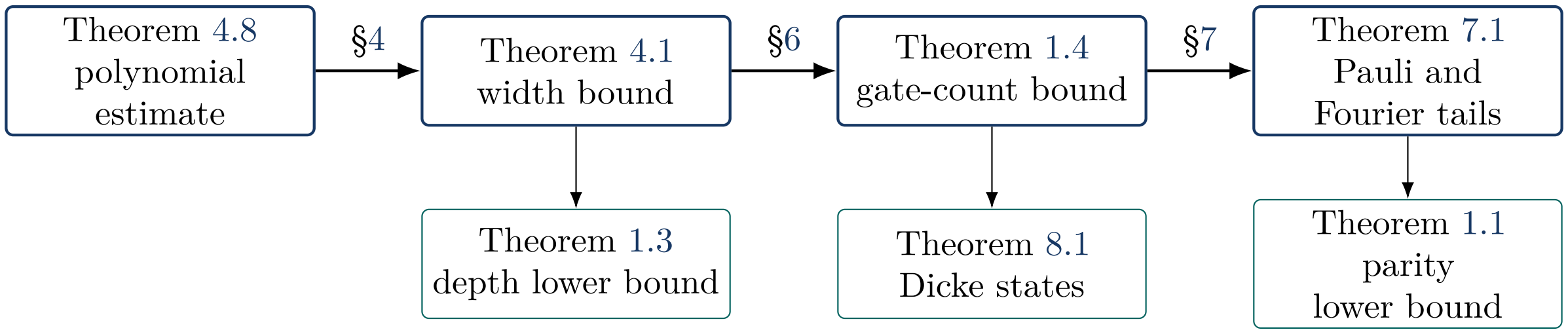
\begin{figure}[t]
\centering
\begin{tikzpicture}[>=Latex,font=\small,
  main/.style={draw=ink,thick,rounded corners=2pt,align=center,
               text width=29mm,minimum height=11mm,inner sep=3pt},
  cons/.style={draw=sea,rounded corners=2pt,align=center,
               text width=29mm,minimum height=11mm,inner sep=3pt}]
 \node[main] (poly)  at (0,0)
      {Theorem~\ref{thm:poly}\\ polynomial estimate};
 \node[main] (width) at (4.2,0)
      {Theorem~\ref{thm:width}\\ width bound};
 \node[main] (gate)  at (8.4,0)
      {Theorem~\ref{thm:gate}\\ gate-count bound};
 \node[main] (tails) at (12.6,0)
      {Theorem~\ref{thm:pauli}\\ Pauli and Fourier tails};
 \node[cons] (depth) at (4.2,-1.95)
      {Theorem~\ref{thm:depth}\\ depth lower bound};
 \node[cons] (dicke) at (8.4,-1.95)
      {Theorem~\ref{thm:dicke}\\ Dicke states};
 \node[cons] (par)   at (12.6,-1.95)
      {Theorem~\ref{thm:parity}\\ parity\\ lower bound};
 \draw[->,thick] (poly)--node[above]{\S\ref{sec:circuit}}(width);
 \draw[->,thick] (width)--node[above]{\S\ref{sec:size}}(gate);
 \draw[->,thick] (gate)--node[above]{\S\ref{sec:fourier}}(tails);
 \draw[->] (width)--(depth);
 \draw[->] (gate)--(dicke);
 \draw[->] (tails)--(par);
\end{tikzpicture}
\caption{How the main statements depend on one another.
Section~\ref{sec:analytic} proves Theorem~\ref{thm:poly} without
reference to circuits. Theorem~\ref{thm:depth} passes through the
size--depth tradeoff of Proposition~\ref{prop:tradeoff}. The Fourier
tail bound also gives Corollary~\ref{cor:learn}.}
\label{fig:structure}
\end{figure}

The proof goes down a chain of reductions, shown in
Figure~\ref{fig:structure}. Parity and the Fourier tails reduce to
localization in terms of the gate count, and this reduces to
localization in terms of the width. The width bound is proved by
induction on the depth, and the induction step comes down to an
estimate for polynomials in two variables, which is where the new ideas
are. We go through these steps in turn. The arrows of
Figure~\ref{fig:structure} are labeled by the sections that carry out
each step.

\subsection{From parity to localization}

Recall the experiment of Section~\ref{sec:intro-loc}. A state that
passes every input test goes through the circuit, the output tests and
the inverse circuit, and we count the input tests that now fail.
Localization says that the amplitude for $r$ or more failures decays
exponentially in $r$, with a decay length that is polylogarithmic in
the size of the circuit.

\begin{figure}[t]
\centering
\begin{tikzpicture}[scale=0.92,>=Latex,font=\small]
 \foreach \y in {3.6,3.3,3.0,2.1,1.8,1.5,0.7,0.4}
   \draw[gray!70] (0,\y)--(10.4,\y);
 \foreach \a/\b/\l in {3.0/2.1/1.1,3.3/1.8/1.25,3.6/1.5/1.4}{
   \draw[sea,thick] (0,\a) to[out=180,in=180,looseness=\l] (0,\b);
   \draw[ochre,thick] (10.4,\a) to[out=0,in=0,looseness=\l] (10.4,\b);}
 \draw[ink,thick,fill=ink!8] (1.7,0.15) rectangle (4.1,2.35);
 \draw[ink,thick,fill=ink!8] (6.2,0.15) rectangle (8.6,2.35);
 \foreach \x in {2.3,2.9,3.5,6.8,7.4,8.0}
   \draw[ink!45,densely dashed] (\x,0.15)--(\x,2.35);
 \fill[ink!55] (3.6,0.27) rectangle (4.0,1.63);
 \fill[ink!55] (6.3,0.27) rectangle (6.7,1.63);
 \node[ink] at (2.6,1.25) {$U$};
 \node[ink] at (7.7,1.25) {$U^\dagger$};
 \node[draw=ochre,thick,fill=ochre!12,inner sep=2.5pt] at (5.15,0.4) {$\Pi$};
 \node[anchor=east] at (-1.0,3.3) {references};
 \node[anchor=east] at (-1.0,1.8) {inputs};
 \node[anchor=east] at (-0.15,0.55) {advice};
 \node[ochre,anchor=west] at (11.45,2.55) {$\ge k$ fail};
 \begin{scope}[font=\footnotesize]
 \node at (0,-0.3) {Bell pairs};
 \node at (2.9,-0.3) {circuit};
 \node at (5.15,-0.3) {output test};
 \node at (7.4,-0.3) {undo};
 \node at (10.4,-0.3) {Bell tests};
 \end{scope}
\end{tikzpicture}
\caption{The experiment behind the Fourier and Pauli tails. Every input
qubit starts in a Bell pair with an idle reference qubit, and the advice
is arbitrary. The circuit is applied, the output qubit is tested, and
the circuit is undone. Localization bounds the amplitude for at least
$k$ of the $n$ Bell tests to fail at the end, and this bounds the Pauli
weight at levels $k$ and above. Only the shaded gate of the last layer
meets the output test, so that layer can be removed first.}
\label{fig:experiment}
\end{figure}
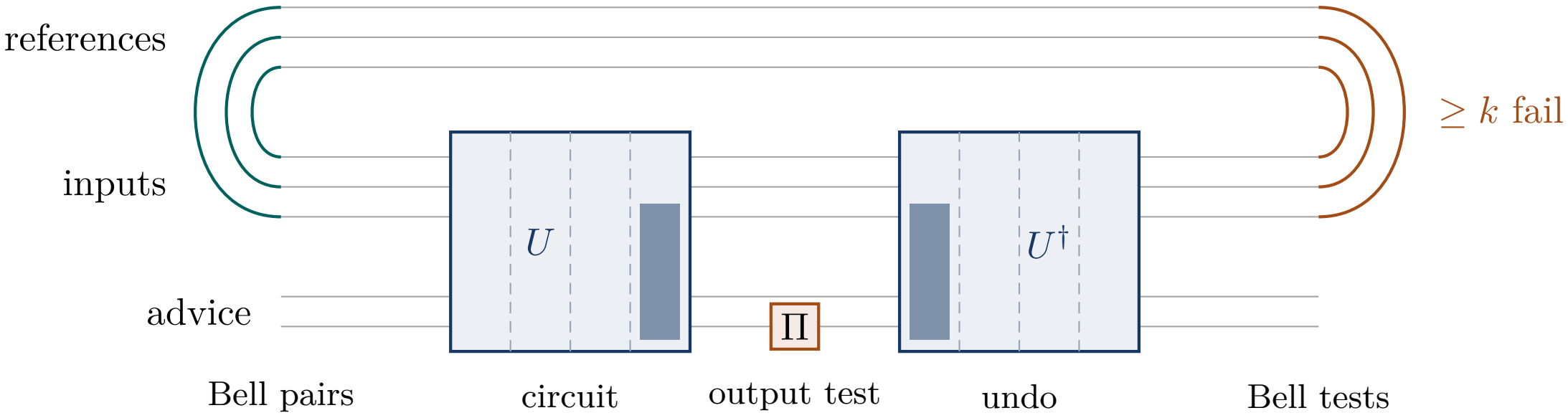

Figure~\ref{fig:experiment} shows the instance of this experiment that
produces Fourier coefficients. Pair each input
qubit with a reference qubit in a Bell state, and let the input test on
each pair be the projection onto that Bell state. This reduction is due
to Grier, Morris, and Vasconcelos~\cite{GMV}. A Pauli operator of weight
$k$ on the input qubits turns the initial state into one that fails
exactly $k$ of the tests. Take the measurement of the output qubit as
the only output test. After this projection and uncomputation, the
overlaps of the unnormalized branch with these states are exactly the
Pauli coefficients of the induced measurement. They include the Fourier
coefficients of the output probability. So the Fourier
weight at levels $k$ and above is at most the squared amplitude for
$k$ or more failures, which localization bounds. Parity is the case
$k=n$. Since the output test touches a single qubit, we can remove the
last layer of the circuit before applying localization, and this is why
the bounds for one output qubit involve $q_{d-1}$ instead of $q_d$.

\subsection{Two-sided moments}

It remains to prove localization, and the core is the induction step
for the width bound. Suppose that circuits of depth $d-1$ on $N$ sites
satisfy localization with decay length $H$, so that the norm at
threshold $i$ is at most $Ee^{-i/H}$. We want the same at depth $d$,
with a decay length not much larger than $H^2$.

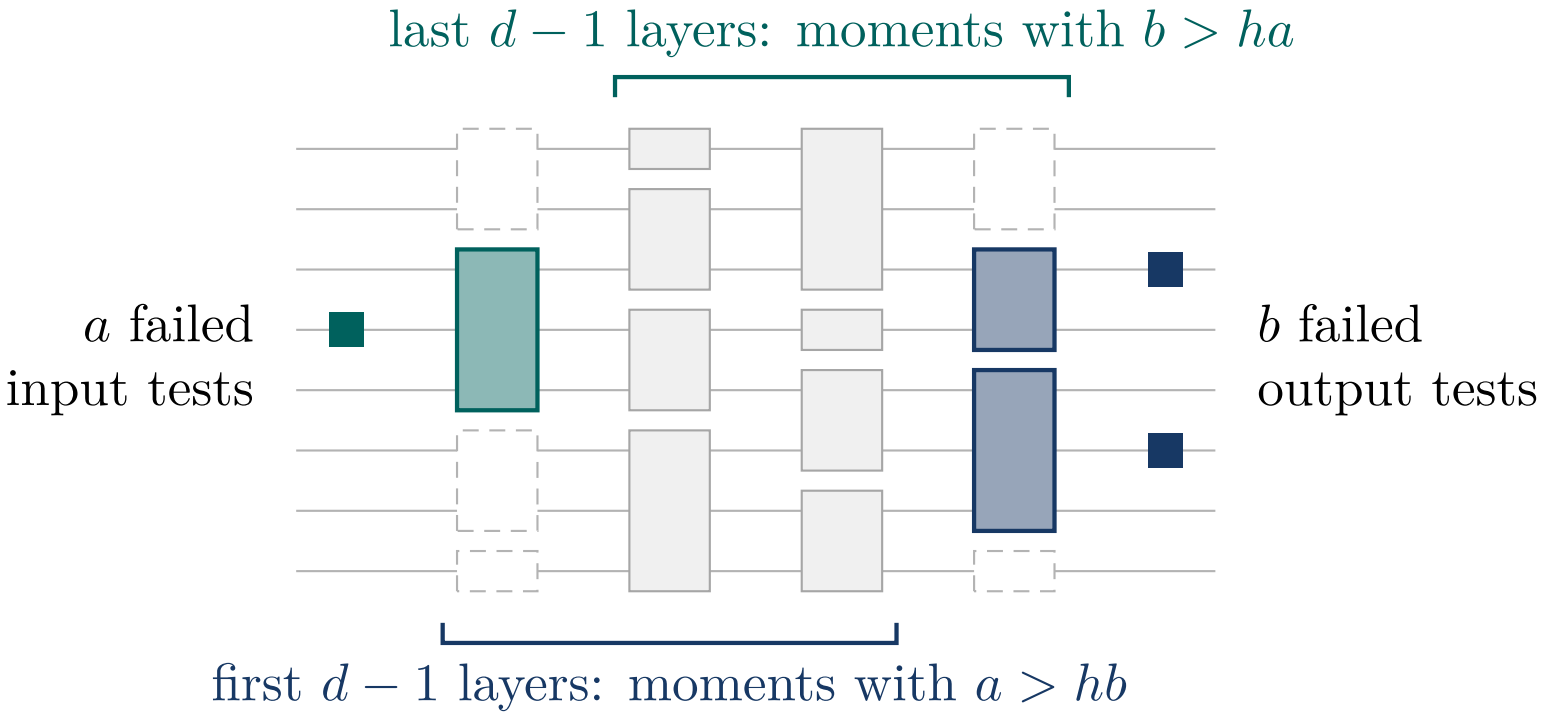
\begin{figure}[t]
\centering
\begin{tikzpicture}[scale=0.95,>=Latex,font=\small,
  neutral/.style={draw=gray!70,fill=gray!12},
  hot/.style={draw=ink,thick,fill=ink!45},
  hotin/.style={draw=sea,thick,fill=sea!45},
  cancel/.style={draw=gray!60,densely dashed,fill=white}]
 \foreach \i in {0,...,7} \draw[gray!60] (0.6,0.42*\i)--(7.0,0.42*\i);
 \foreach \x/\lo/\hi/\sty in {
   2.0/6/7/cancel, 2.0/3/5/hotin, 2.0/1/2/cancel, 2.0/0/0/cancel,
   3.2/7/7/neutral, 3.2/5/6/neutral, 3.2/3/4/neutral, 3.2/0/2/neutral,
   4.4/5/7/neutral, 4.4/4/4/neutral, 4.4/2/3/neutral, 4.4/0/1/neutral,
   5.6/6/7/cancel, 5.6/4/5/hot, 5.6/1/3/hot, 5.6/0/0/cancel}
   \draw[\sty] (\x-0.28,0.42*\lo-0.14) rectangle (\x+0.28,0.42*\hi+0.14);
 \fill[sea] (0.83,1.56) rectangle (1.07,1.80);
 \fill[ink] (6.53,1.98) rectangle (6.77,2.22);
 \fill[ink] (6.53,0.72) rectangle (6.77,0.96);
 \draw[ink,thick] (1.62,-0.36)--(1.62,-0.5)--(4.78,-0.5)--(4.78,-0.36);
 \node[ink,below] at (3.2,-0.5) {first $d-1$ layers: moments with $a>hb$};
 \draw[sea,thick] (2.82,3.3)--(2.82,3.44)--(5.98,3.44)--(5.98,3.3);
 \node[sea,above] at (4.4,3.44) {last $d-1$ layers: moments with $b>ha$};
 \node[anchor=east,align=right] at (0.45,1.47) {$a$ failed\\ input tests};
 \node[anchor=west,align=left] at (7.15,1.47) {$b$ failed\\ output tests};
\end{tikzpicture}
\caption{One circuit, two shorter circuits. A product of $b$ failed
output tests meets at most $b$ gates of the last layer. Expanding these
gates leaves the first $d-1$ layers, and localization for that circuit
controls the moments with $a>hb$. In the same way, $a$ failed input
tests meet at most $a$ gates of the first layer, and the last $d-1$
layers control the moments with $b>ha$. In each outer layer the dashed
gates meet no test and cancel when that layer is removed. The example
($d=4$, $a=1$, $b=2$) illustrates this cancellation. Neither wedge
inequality holds for these orders.}
\label{fig:twosided}
\end{figure}

A circuit of depth $d$ contains two circuits of depth $d-1$, obtained
by removing its last layer or its first (Figure~\ref{fig:twosided}). Earlier
localization proofs use both
as well, as Gretta and Joshi emphasize~\cite[Section~5.1.2]{GJ}. Those
proofs approximate the zero-count projection by a polynomial on an
initial interval of counts. Beyond that interval the polynomial can
grow rapidly, and to control the error they invoke localization for the
inverse circuit at the \emph{same depth} and a larger threshold. This
creates a second induction, over thresholds, inside the induction over
the depth~\cite[Sections~5.2--5.3]{GMV}. Our approach is to treat the
circuit and its inverse symmetrically from the start. We record both in
the mixed moments of the two counts, and then the inverse circuit is
needed only at the \emph{preceding depth}. The induction over
thresholds disappears, and what is left is a single recurrence for the
decay length.

\begin{figure}[t]
\centering
\begin{tikzpicture}[scale=0.9,>=Latex,font=\small]
 \fill[gray!8] (0,0) rectangle (3,3);
 \draw[->,gray!80] (0,0)--(4.9,0) node[right,text=black] {$x$};
 \draw[->,gray!80] (0,0)--(0,3.8) node[above,text=black] {$y$};
 \draw[ink,very thick] (3,0)--(3,3)--(0,3);
 \draw[sea,very thick] (0,0)--(3,0);
 \draw[ochre,dashed,thick,->] (3.08,2.9) to[bend left=28] (4.0,0.16);
 \fill[ink] (3,3) circle (2.3pt);
 \fill[ochre] (4.0,0) circle (2.5pt);
 \node[ink,above right] at (3,3) {moments $c_{ab}$};
 \node[ink,above] at (1.4,3.02) {$T$ constant};
 \node[sea,above] at (1.5,0.02) {tail measure};
 \node[below] at (3,-0.05) {$1$};
 \node[left] at (0,3) {$1$};
 \node[ochre,below] at (4.25,-0.05) {$1+u$};
 \node at (1.5,-0.85) {(a)};
\end{tikzpicture}\hfill
\begin{tikzpicture}[scale=0.9,>=Latex,font=\small]
 \fill[ink!10] (0,0)--(6.2,0)--(6.2,2.0667)--cycle;
 \fill[sea!12] (0,0)--(0,4.6)--(1.5333,4.6)--cycle;
 \fill[pattern=north east lines,pattern color=ochre!45]
      (0,0)--(6.2,2.0667)--(6.2,4.6)--(1.5333,4.6)--cycle;
 \draw[->,gray!80] (0,0)--(6.75,0) node[right,text=black] {$a$};
 \draw[->,gray!80] (0,0)--(0,5.1) node[above,text=black] {$b$};
 \draw[ink,thick] (0,0)--(6.2,2.0667);
 \draw[sea,thick] (0,0)--(1.5333,4.6);
 \draw[ochre,dashed,thick] (0,0)--(4.6,4.6);
 \node[ink,right] at (6.25,2.07) {$a=hb$};
 \node[sea,above] at (1.6,4.6) {$b=ha$};
 \node[ochre,above right] at (4.5,4.5) {$a=b$};
 \node[ink,fill=ink!10,inner sep=1.5pt] at (4.4,0.62)
      {$|c_{ab}|\le E(CH)^{a}$};
 \node[sea,left] (up) at (-0.3,3.5) {$|c_{ab}|\le E(CH)^{b}$};
 \draw[sea,thin,->] (up.east)--(0.5,3.5);
 \node[fill=white,inner sep=2.5pt,align=center] at (4.25,2.95)
      {neither wedge\\ estimate applies};
 \node[below] at (3.1,-0.02) {$c_{a0}=0\ \ (a\ge1)$};
 \node at (3.1,-0.85) {(b)};
\end{tikzpicture}
\caption{\textbf{(a)}~What is known about $T$ and what is needed. Its Taylor
coefficients at $(1,1)$ are the mixed moments $c_{ab}$, and $T$ is
constant on the edges $x=1$ and $y=1$. On the edge $y=0$ it is the
generating function of the tail measure, and a bound at $(1+u,0)$,
just outside the square, gives a tail with decay length about $1/u$.
\textbf{(b)}~The orders $(a,b)$ of the Taylor coefficients $c_{ab}$ of
$T$ at $(1,1)$. Removing the last layer of the circuit controls the
lower wedge, and removing its first layer controls the upper wedge
(Lemma~\ref{lem:mom}). Here $h=\lceil\log(10N)\rceil$, drawn with
$h=3$, and the coefficients on the two axes vanish except $c_{00}$.
The coefficients in the hatched cone, which contains the diagonal,
are controlled only through the Gaussian growth of the transformed
polynomial on the real plane.}
\label{fig:wedges}
\end{figure}
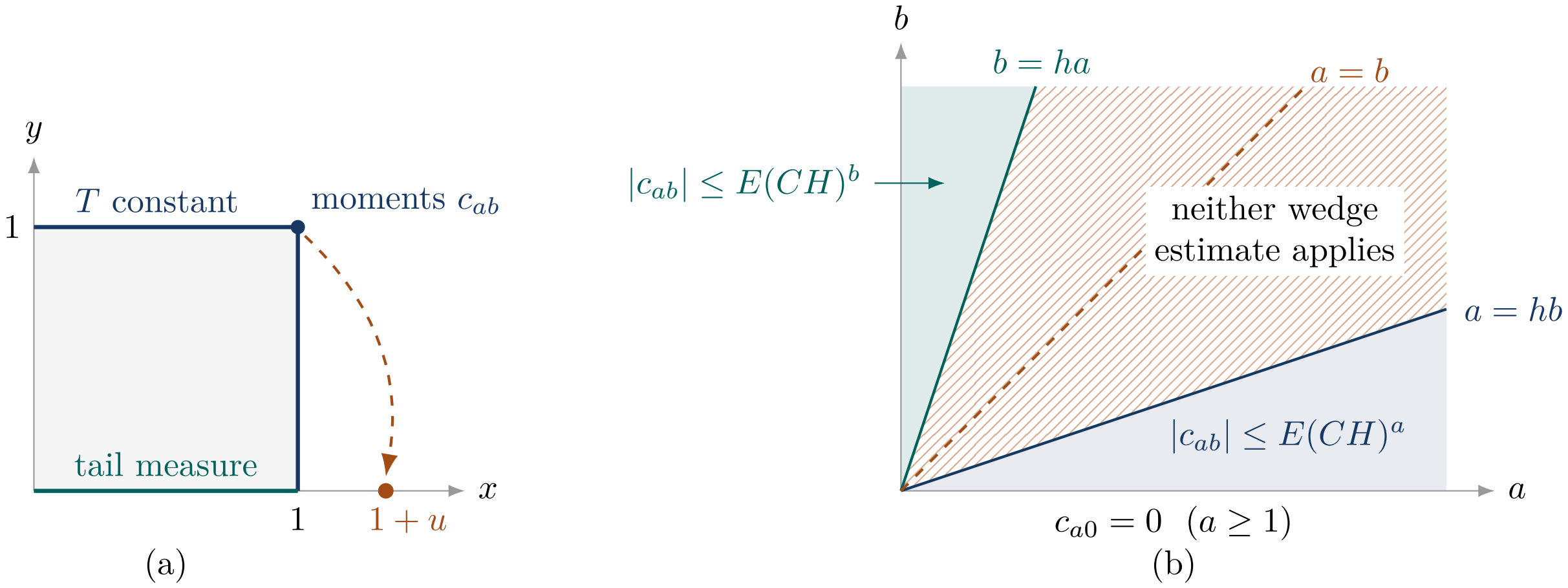

\paragraph{A polynomial in two variables.}
Start with a unit vector $v$ satisfying $Mv=0$. The target quantity is
the tail of a positive measure, with mass $\norm{M_{=i}K_0v}^2$ at
$i$. To see what information a circuit layer gives about this measure,
introduce a second variable and form
\[
 T(x,y)=\langle v,K_0 x^M y^K v\rangle .
\]
Here $0^K$ means $K_0$. At $y=0$ the polynomial is the generating
function of the measure of interest, so a bound on $T(1+u,0)$ for some
$u>0$ bounds the tail at threshold $r$ by a multiple of $(1+u)^{-r}$.
The goal is to take $u$ as large as possible. Near $(1,1)$ its Taylor
coefficients $c_{ab}=[u^aw^b]T(1-u,1-w)$ are, up to sign, matrix
elements of $\binom Ma\binom Kb$. Because $K_0$ stands on the left and
$v=M_0v$ on the right, we can use the circuit in either direction. In terms of this expansion the target $(1+u,0)$ sits at $-u$ in the
first variable, on the far side of the corner from the square
(Figure~\ref{fig:wedges}(a)).

\paragraph{What one layer gives.}
The operator $\binom Kb$ is a sum of conjugates of tests on $b$ sites,
and at most $b$ gates in the last layer meet any such test
(Figure~\ref{fig:twosided}). Expanding these gates and applying
localization to what remains gives $N^{O(b)}Ee^{-i/H}$ at input count
$i$, and taking the $a$th binomial moment then costs about $H^a$. When
$a>hb$, where $h=\lceil\log(10N)\rceil$, the factor $N^{O(b)}$
is only exponential in $a$, so $|c_{ab}|\le E(CH)^a$. Running the
argument backwards gives $|c_{ab}|\le E(CH)^b$ for $b>ha$.
The result is shown in Figure~\ref{fig:wedges}(b). There are two wedges
of controlled coefficients. The cone between them contains the
diagonal $a=b$, where neither wedge estimate applies.

The diagonal terms alone can account for the entire nonconstant part
of $T$. On a single qubit, take $v=\ket0$, $M=\proj1$, and
$K=\proj{-}$. Then
\[
 T(x,y)=\tfrac14(1+x+y-xy),\qquad
 T(1-u,1-w)=\tfrac12-\tfrac14uw .
\]
Tensor powers raise both expressions to the corresponding power and
still give only diagonal Taylor coefficients. The negative sign in
the first expression shows why the monomial coefficients cannot in
general be treated as joint probabilities.

\subsection{The analytic problem}

The wedge bounds grow geometrically and leave the diagonal cone
uncovered. They therefore give no useful termwise estimate for
$T$ at $(1+u,0)$.
Instead we divide its coefficients by factorials and form
\[
 P(s,t)=\sum_{a,b}\frac{c_{ab}}{a!\,b!}s^{2a}t^{2b}.
\]
The transform sends each monomial $x^iy^j$ to a product of Laguerre
polynomials in $s^2$ and $t^2$. Since the coefficients of $T$ are
bounded and Laguerre polynomials are bounded by Gaussians, $P$ has
Gaussian growth on the real plane, even where a termwise bound on its
Taylor series would be useless. This is the only information we have
about the diagonal cone. The inverse transform at the point $(1+u,0)$
integrates $P(\ii\sqrt{ux},\sqrt y)$ against $e^{-x-y}\,dx\,dy$ on the
positive quadrant. Only the first argument leaves the real axis,
because the point lies beyond $x=1$. Everything therefore reduces to a
question about the growth of polynomials.

Stripped of lower-order terms, the question is this. Let $P(s,t)$ be a
polynomial of degree at most $2N$ in each variable, and suppose that
\begin{align*}
 |P(s,t)|&\le e^{(s^2+t^2)/2} &&\text{for real $s$ and $t$,}\\
 \bigl|[s^kt^l]P\bigr|&\le\bigl(\chi/\sqrt j\,\bigr)^{j}
 &&\text{for }j=\max(k,l)>h\min(k,l).
\end{align*}
Then, up to a factor $e^{O(\log^2N)}$,
\[
 |P(s,t)|\le\exp\bigl(t^2/2+O(A|st|+A^2|s|^2)\bigr)
 \qquad\text{for complex $s$ and real $t$,}
\]
where $A$ is $\chi^2$ times a power of $\log N$. This is
Theorem~\ref{thm:poly}. In the application $\chi^2$ is a constant
multiple of $H$, the first hypothesis comes from the Laguerre transform,
and the second from the two wedges. Near the diagonal we have no direct wedge
estimate. The model to keep in mind there is the series
$\sum_k (A st)^k/k!$.

\begin{figure}[t]
\centering
\begin{tikzpicture}[>=Latex,font=\small,
  box/.style={draw=ink,thick,rounded corners=2pt,align=center,
              text width=33mm,minimum height=15mm,inner sep=3pt}]
 \node[box] (hyp) at (0,0)
   {bounds on rows $P_k(t)$ and coefficients $a_{kl}$, with multiplier $F$};
 \node[box] (env) at (5.7,0)
   {growth of $P(\cdot,t)$ for complex $s$: an envelope of order $\rho<1$};
 \node[box] (row) at (11.4,0)
   {better bounds on the rows for real $t$};
 \draw[->,thick] (hyp)--node[below]{\footnotesize Lemma~\ref{lem:pre}}(env);
 \draw[->,thick] (env)--node[below]{\footnotesize Lemma~\ref{lem:strict}}(row);
 \draw[->,thick] (row.south)--++(0,-0.75)-|
   node[pos=0.25,below]{\footnotesize Lemma~\ref{lem:transfer}:
   an annulus in $t$ improves the coefficient bounds by a factor of two}
   (hyp.south);
 \node[draw=sea,rounded corners=2pt,inner sep=3pt] (real) at (8.55,1.5)
   {\footnotesize Gaussian bound for real $s$};
 \draw[->,sea,thick] (real.south)--(8.55,0.08);
\end{tikzpicture}
\caption{The bootstrap behind Theorem~\ref{thm:poly}. Set $L=\log(10N)$
and let $E$ be the prefactor in the real Gaussian bound. One trip
around the loop replaces the multiplier $F\ge E e^{L^2}$ by
$\max\{E e^{L^2},F/2\}$, so the least such $F$ is $E e^{L^2}$.
The gain comes from comparing the envelope with the Gaussian bound
on the real axis.}
\label{fig:loop}
\end{figure}
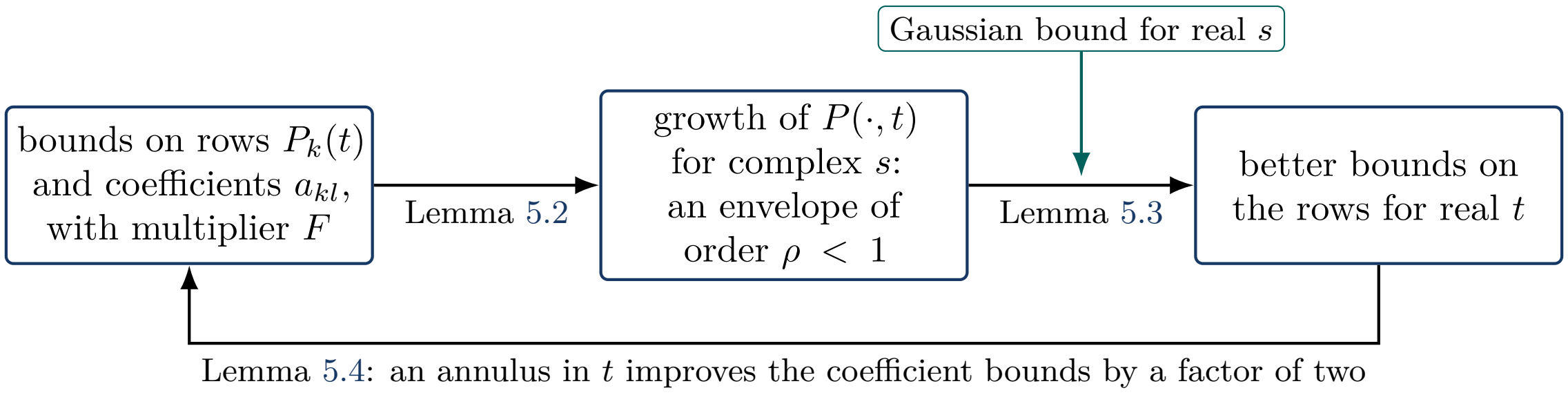

The proof is a bootstrap. For real $t$ we control entire rows
$P_k(t)=[s^k]P(s,t)$, which preserves the cancellations in $t$, and for
small $t$ we need bounds on individual coefficients as well. The two
families feed each other (Figure~\ref{fig:loop}). Bounds on rows and
coefficients give a bound on the growth of $P(\cdot,t)$ in the complex
plane, which we call the envelope, and Cauchy's estimate turns a growth
bound back into bounds on the rows. We impose both families of bounds
with an unknown common multiplier $F$, and prove that one trip around
this loop improves both by a constant factor if $F$ is large. Hence $F$
is not large.

The delicate point is the improvement of the row bounds. Fix a real
$t\ne0$. Even the model bounds $|P(s,t)|\le e^{A|st|}$ for complex $s$
and $|P(s,t)|\le1$ for real $s$ cannot by themselves give the
exponential gain we need over Cauchy's estimate for $P_k(t)$.
The entire function $e^{-\ii Ast}$ has only diagonal coefficients and
attains $e^{A|st|}$ in modulus on the ray $s=\ii y$ with $yt\ge0$.
Its $k$th coefficient in $s$ has modulus $(A|t|)^k/k!$, only a factor
of $\Theta(\sqrt{k})$ below the optimal Cauchy bound $(eA|t|/k)^k$.
This is where the degree bound enters. It lets us vary the coefficient
scale with $k$, replacing $A$ by $A_k=A(2N/k)^{1/\log(10N)}$, which
stays between $A$ and $eA$. The principal term in the exponent of the
envelope is then proportional to $|st|^\rho$ with
$\rho=1-\Theta(1/\log N)$. The envelope also has a prefactor independent
of $s$ and an error quadratic in $|s|$, and at the chosen radius this
error contributes only $o(k/\log N)$ to the exponent.

An envelope of order $\rho<1$ can be improved by the maximum principle.
For real $s$ the polynomial is bounded by the Gaussian hypothesis, and
for complex $s$ by the envelope. Comparing $\log|P(\cdot,t)|$ with a
harmonic function in each of the two quadrants of the upper half-plane
improves the envelope on the bisectors of these quadrants. A second
comparison, in the quadrant between the two bisectors, improves it on
the imaginary axis itself (Figure~\ref{fig:sectors}). The gain in the
exponent is proportional to $(1-\rho)k$ and would vanish at $\rho=1$.
Up to error terms, the comparison also halves $J=\log(F/E)$. An annulus
argument then transfers the improvement from the rows back to the
individual coefficients, which closes the bootstrap.

Finally, the inverse transform works at $u$ of order $A^{-2}$, which is
why the decay length is squared at each step. The recurrence is
$H\mapsto O(H^2\log^{9}N)$, and it gives the
sequence~\eqref{eq:q}. The power $9$ comes from the convenient choice
$p_A=9/2$ in Theorem~\ref{thm:poly}. Any $p_A>4$ would do, and we have
not tried to optimize the exponents.

\subsection{From width to gate count}

The induction gives a bound in terms of the number $N$ of sites, with a
prefactor $e^{O(\log^2N)}$. Section~\ref{sec:size} turns it into
Theorem~\ref{thm:gate} by two short arguments. A tensor-power trick
removes the prefactor. We apply the width bound to $N$ disjoint copies
of the circuit and take $N$th roots. To pass from sites to gates, we
merge the sites that lie in the same gates, which leaves at most
$(G+1)^d$ of them, and then split the merged groups at random so that
$r$ failed tests still land in $r$ different groups with probability at
least one half.

\section{Preliminaries}\label{sec:prelim}

\subsection{Circuits, tests and counts}

This section is self-contained and repeats the definitions of
Section~\ref{sec:intro-loc}.

\paragraph{Circuits.}
A \emph{site} is a finite-dimensional Hilbert space, and all operators
act on the tensor product of $N$ sites. For an operator $X$ on one
site, $(X)_i$ denotes $X$ acting on site $i$ and the identity
elsewhere. A \emph{gate} with \emph{support} $S$, a nonempty set of
sites, is a unitary of the form \eqref{eq:phase}, that is,
$\id+(e^{\ii\theta}-1)\bigotimes_{i\in S}R_i$ with $\theta$ real and
each $R_i$ an orthogonal projection on site $i$. A
\emph{layer} is a product of gates with pairwise disjoint supports. A
circuit of depth $d$ consists of $d$ layers, with a tensor product of
one-site unitaries applied before the first layer, between consecutive
layers, and after the last. Its size $G$ is the total number of gates.
Empty layers are allowed, so a circuit of depth at most $d$ may be
regarded as a circuit of depth exactly $d$. We use four closure
properties of this model.
\begin{itemize}
\item \emph{Inverses.} The inverse of the gate \eqref{eq:phase} is the
same gate with $\theta$ replaced by $-\theta$. Hence $U^\dagger$ is a
circuit of the same depth and size as $U$.
\item \emph{One-site unitaries.} Conjugating a gate by a tensor
product of one-site unitaries gives a gate of the form
\eqref{eq:phase} with conjugated projections. The one-site unitaries
of a circuit can therefore be moved to the output, where they are
absorbed into the output tests.
\item \emph{Merging.} If each of several sites lies in the supports of
the same gates, they may be merged into a single site. Each gate keeps
the form \eqref{eq:phase}, with the tensor product of the merged
projections as its new local projection.
\item \emph{Reference systems.} A site may be enlarged by an idle
system on which every gate acts as the identity. The gates keep the
form \eqref{eq:phase} with $R_i$ replaced by $R_i\otimes\id$.
\end{itemize}

\paragraph{Tests and counts.}
On every site $i$ fix two orthogonal projections, the input test
$\Pin_i$ and the output test $\Pout_i$. The \emph{counts} are the
operators $M=\sum_i(\id-\Pin_i)_i$, $D=\sum_i(\id-\Pout_i)_i$ and
$K=U^\dagger DU$ of \eqref{eq:counts}. The
summands of $M$ are commuting projections, and so are those of $D$, so
every count has spectrum in $\{0,\ldots,N\}$. For a count $X$ we write
$X_{=j}$ and $X_{\ge r}$ for its spectral projections onto the
eigenvalue $j$ and onto the eigenvalues at least $r$, and we
abbreviate $X_0=X_{=0}$. For real $r$ we have
$X_{\ge r}=X_{\ge\lceil r\rceil}$, and the same rounding applies to
Pauli weights. Thus $M_0=\bigotimes_i\Pin_i$,
$D_0=\bigotimes_i\Pout_i$ and $K_0=U^\dagger D_0U$. A
\emph{product test} is a tensor product of orthogonal projections, one
on each site, and its support is the set of sites carrying a
nonidentity factor. Thus $M_0$ and $D_0$ are product tests. For
$d\ge0$ and $N\ge1$ let
\[
 \loc_{d,N}(r)=\sup\,\norm{M_{\ge r}K_0M_0},
\]
where the supremum is over all circuits of depth at most $d$ on $N$
sites, with any number of gates and all finite local dimensions, and
over all tests. It is nondecreasing in $N$, because idle sites with
trivial tests can be added, and nonincreasing in $r$. We use the
elementary bound
\begin{equation}\label{eq:half}
 \norm{M_{\ge r}K_0M_0}
 =\norm{M_{\ge r}(K_0-\id/2)M_0}\le 1/2\qquad(r\ge1),
\end{equation}
which holds because $M_{\ge r}M_0=0$ and $2K_0-\id$ is unitary.

\subsection{Conventions}

Throughout Sections~\ref{sec:circuit} and~\ref{sec:analytic} we put
\[
 L=\log(10N),\qquad h=\lceil L\rceil .
\]
The letters $C$, $C'$ and $c$ denote positive absolute constants whose
values may change from one occurrence to the next. The constants
$C_0$, $C_1$, $c_\ast$ and $N_0$ are fixed absolute constants. A
subscript $d$ indicates dependence on the depth: $c_d$ is the constant
of Theorems~\ref{thm:parity} and~\ref{thm:pauli}, $\kappa_d$ that of
Theorem~\ref{thm:gate}, and $\kappa'_d$ that of
Lemma~\ref{lem:tensor}. All norms
on vectors are Euclidean, operators carry the operator norm, and inner
products are linear in the second argument. We write $X\preceq Y$ if
$Y-X$ is positive semidefinite. 

\section{From circuit layers to mixed moments}\label{sec:circuit}

The core of the paper is a bound in terms of the number of sites.

\begin{theorem}[Uniform width bound]\label{thm:width}
There exist absolute constants $C_0\ge1$ and $N_0$ such that for all
$N\ge N_0$, $d\ge1$, and integers $r\ge0$,
\begin{equation}\label{eq:width}
 \loc_{d,N}(r)\le \exp(3L^2-r/H_d),\qquad
 H_1=C_0 L,\qquad H_{j+1}=C_0 L^{9}H_j^2 .
\end{equation}
Explicitly, $H_d=C_0^{2^d-1}L^{q_d}$.
\end{theorem}

The proof is by induction on $d$. Section~\ref{sec:single} treats a
single layer. Sections~\ref{sec:removal} and~\ref{sec:T} extract from
the induction hypothesis the available information about mixed
moments. Section~\ref{sec:induction} completes the induction with an
analytic estimate, which is proved in Section~\ref{sec:analytic}.

\subsection{A single layer}\label{sec:single}

We first record an estimate that controls a large number of failures
inside one gate. For the depth-zero bound on qubits in
Corollary~\ref{cor:all}, see~\cite[Lemma~4]{OAI}.

\begin{lemma}[Products of projections]\label{lem:chain}
For orthogonal projections $P,Q_1,\ldots,Q_m$ on one site, $m\ge1$,
\[
 \norm{(\id+(\id-P)/m)^{1/2}Q_m\cdots Q_1P}\le1 .
\]
\end{lemma}
\begin{proof}
Fix a vector $v$, and let $v_0=Pv$ and $v_j=Q_jv_{j-1}$. Since each
$Q_j$ is an orthogonal projection,
$\norm{v_{j-1}}^2=\norm{v_j}^2+\norm{v_j-v_{j-1}}^2$, and summing
gives $\sum_j\norm{v_j-v_{j-1}}^2=\norm{v_0}^2-\norm{v_m}^2$.
Since $(\id-P)v_0=0$, Cauchy--Schwarz implies
\[
 \norm{(\id-P)v_m}^2\le \norm{v_m-v_0}^2
 \le m(\norm{v_0}^2-\norm{v_m}^2).
\]
Hence $\norm{v_m}^2+\norm{(\id-P)v_m}^2/m\le\norm{v_0}^2\le\norm v^2$,
and the left side is the squared norm of
$(\id+(\id-P)/m)^{1/2}v_m$.
\end{proof}

\begin{corollary}[Expanding all gates]\label{cor:all}
For every circuit of depth $d\ge0$ with $G$ gates and all tests,
\begin{equation}\label{eq:all}
 \norm{(1+1/(2d+1))^{M/2}K_0 M_0}\le 9^G.
\end{equation}
In particular $\loc_{0,N}(r)\le2^{-r/2}$.
\end{corollary}
\begin{proof}
Move the one-site unitaries of $U$ to the output and absorb them into
$D_0$ (Section~\ref{sec:prelim}), so that $U$ is a product of $G$
gates. Write each gate of $U$ and of $U^\dagger$ in
$K_0=U^\dagger D_0U$ as the sum of its two terms in \eqref{eq:phase}.
Their coefficients have moduli $1$ and $|e^{\pm\ii\theta}-1|\le2$, so
$K_0$ becomes a sum of $4^G$ operators whose coefficients have total
modulus at most $3^{2G}=9^G$. Each of these operators is a tensor
product over the sites. The gates of a layer have disjoint supports,
so the factor of such an operator on site $i$ is a product of at most
$2d+1$ orthogonal projections: at most one from each layer of $U$,
the output test
$\Pout_i$, and at most one from each layer of $U^\dagger$. Put
$m=2d+1$ and pad with identities to exactly $m$ projections. Since
\[
 (1+1/m)^{M/2}=\bigotimes_i\bigl(\id+(\id-\Pin_i)/m\bigr)^{1/2}
 \qquad\text{and}\qquad M_0=\bigotimes_i\Pin_i ,
\]
Lemma~\ref{lem:chain} with $P=\Pin_i$ on every site shows that each
of the $4^G$ operators $X$ satisfies
$\norm{(1+1/m)^{M/2}XM_0}\le1$. The triangle inequality gives
\eqref{eq:all}. For $d=0$ it reads $\norm{2^{M/2}D_0M_0}\le1$, and
the last assertion follows from $M_{\ge r}\preceq2^{-r}\,2^{M}$.
\end{proof}

The factor $9^G$ makes \eqref{eq:all} useless when there are many
gates. At depth one we use instead that $K_0$ and $M_0$ factor over
the supports of the gates, even if the initial state is entangled
across them.

\begin{lemma}[Depth one]\label{lem:one}
There is an absolute constant $C$ such that
$\loc_{1,N}(r)\le\exp(1/2-r/(CL))$ for all $N\ge1$ and $r\ge0$.
\end{lemma}
\begin{proof}
Move the one-site unitaries to the output. Partition the sites into
\emph{blocks}: the supports of the gates, and one singleton for every
remaining site. Then $K_0$ and $M_0$ are tensor products over the
blocks, and $M$ is the sum of the counts of the blocks.

Fix one block. Write $M'$ for the count of its sites, $P=M'_0$, and
$Q$ for the factor of $K_0$ on the block, which is an orthogonal
projection. The block carries a circuit of depth one with at most one
gate, so Corollary~\ref{cor:all} gives
$\norm{(4/3)^{M'/2}QP}\le9$. Put $r_0=\lceil 40L\rceil$ and
$\lambda=(\log 2)/r_0$. We claim that
\begin{equation}\label{eq:block}
 P Q e^{\lambda M'} Q P\preceq (1+1/N)P .
\end{equation}
As a function of the count $j$, the weight $e^{\lambda j}$ equals one
at $j=0$ and is at most two for $1\le j\le r_0$. For $j>r_0$ it is at
most $\eps\,(4/3)^j$ with
$\eps=(e^\lambda/(4/3))^{r_0}=2(3/4)^{r_0}$, because $e^\lambda<4/3$.
Hence $e^{\lambda M'}\preceq(2\id-P)+\eps\,(4/3)^{M'}$, and
\[
 P Q e^{\lambda M'} Q P
 \preceq \bigl(2PQP-(PQP)^2\bigr)+81\,\eps\,P .
\]
The first term on the right is at most $P$, because
$0\preceq PQP\preceq P$ and $2y-y^2\le1$ for $0\le y\le1$. The second
term uses the bound $9$ above. Finally
$81\,\eps=162\,(3/4)^{r_0}\le1/N$, because
$(3/4)^{40L}\le(10N)^{-11}$. This proves \eqref{eq:block}.

Taking the tensor product of \eqref{eq:block} over the at most $N$
blocks yields $\norm{e^{\lambda M/2}K_0M_0}^2\le(1+1/N)^N\le e$.
Since $M_{\ge r}\preceq e^{-\lambda r}e^{\lambda M}$, it follows that
$\norm{M_{\ge r}K_0M_0}\le e^{1/2-\lambda r/2}$, and
$\lambda/2\ge1/(CL)$.
\end{proof}

\subsection{Removing a layer in either direction}\label{sec:removal}

We give the layer expansion for arbitrary local dimensions and ranks.
The factorization outside the test support and the $9^b$ coefficient
bound appear in the proof of~\cite[Proposition~4.1]{OAIb}.
For qubit versions of the projection expansion see~\cite[Lemma~3]{GJL},
\cite[Lemma~3.3]{SW} and~\cite[Lemma~6.1]{GJ}. For qubit reflection layers,
Kintali obtains the factor $36^b$ in the proof of~\cite[Corollary~16]{KinFour}
and $18^b$ in~\cite[Lemma~3]{Kin}.

\begin{lemma}[Layer removal]\label{lem:remove}
Let $d\ge1$ and $b\ge0$ be integers. Let $U$ be a circuit of depth at
most $d$ and $\Pi$ a product test supported on at most $b$ sites.
Pad $U$ to depth $d$ if needed and let $V$ be its depth-$(d-1)$ prefix.
There are finitely many product tests $\Pi^{(j)}$ and scalars $\lambda_j$ such that
\begin{equation}\label{eq:remove}
 U^\dagger \Pi U=\sum_j\lambda_j V^\dagger \Pi^{(j)} V,
 \qquad \sum_j|\lambda_j|\le36^b .
\end{equation}
Consequently, for every integer $r\ge0$,
\begin{equation}\label{eq:bin}
 \left\|M_{\ge r}\binom Kb M_0\right\|
 \le (36N)^b\loc_{d-1,N}(r).
\end{equation}
\end{lemma}
\begin{proof}
Write $U$ as $V$ followed by one layer and a final tensor product of
one-site unitaries.
Absorb the latter into $\Pi$, which remains a product test with the
same support. At most $b$ gates of the last layer meet this support.
The others commute with $\Pi$ and cancel. Expand each remaining gate
on both sides at total cost at most $9^b$ in absolute coefficients.
Outside the support of $\Pi$, the local factor of each resulting term
is an identity or an orthogonal projection, since any two nonidentity
factors there are equal. On the support each local factor is a
contraction.

Every contraction is a linear combination of orthogonal projections
with sum of absolute coefficients at most four. Indeed, its Hermitian
real and imaginary parts are differences of positive contractions, and
a positive contraction $Y$ is the integral
$\int_0^1\mathbf{1}_{[t,1]}(Y)\,dt$, a finite convex combination of
projections by the spectral theorem. Applying this decomposition on
the $b$ sites proves \eqref{eq:remove}, with no rank dependence.

By spectral calculus, $\binom Kb=U^\dagger\binom Db U$.
The operator $\binom Db$ is the sum over $b$-subsets of the sites
of the product of their failure projections. This identity holds on
every joint eigenspace of the commuting projections
$(\id-\Pout_i)_i$. Each product is a product test supported on at most
$b$ sites. Apply \eqref{eq:remove} to each of the at most $N^b$ products.
The resulting tests $\Pi^{(j)}$ may have arbitrary support, as allowed
in the definition of $\loc_{d-1,N}$, so
$\norm{M_{\ge r}V^\dagger\Pi^{(j)} VM_0}\le\loc_{d-1,N}(r)$.
\end{proof}

\subsection{The moment polynomial}\label{sec:T}

Fix a circuit $U$ of depth at most $d$ on $N$ sites, and fix tests.
If $M_0=0$ then $\norm{M_{\ge r}K_0M_0}=0$. Otherwise fix a unit
vector $v\in\ran M_0$. The \emph{moment polynomial} of
Section~\ref{sec:idea} is
\[
 T(x,y)=\langle v,K_0\,x^My^K v\rangle ,\qquad 0^K=K_0 .
\]
It has two useful expansions,
\begin{align}
 T(x,y)&=\sum_{i,j=0}^N T_{ij} x^i y^j,
 &T_{ij}&=\langle v,K_0 M_{=i} K_{=j} v\rangle , \label{eq:T}\\
 T(1-u,1-w)&=\sum_{a,b=0}^N c_{ab}u^aw^b,
 &c_{ab}&=(-1)^{a+b}
 \left\langle v,K_0\binom Ma\binom Kb v\right\rangle .\label{eq:c}
\end{align}

\begin{lemma}[Basic properties]\label{lem:T}
The coefficients in \eqref{eq:T} and \eqref{eq:c} satisfy the
following.
\begin{enumerate}[label=\textup{(\roman*)},leftmargin=2.4em,itemsep=2pt,topsep=4pt]
\item $|T_{ij}|\le1$ for all $i$ and $j$, and $|c_{00}|\le1$.
\item $T_{i0}=\norm{M_{=i}K_0v}^2$. Hence $T(x,0)$ is the generating
function of the measure whose tail is $\norm{M_{\ge r}K_0v}^2$.
\item $T(x,1)$ and $T(1,y)$ are constant. Equivalently, $c_{a0}=0$
for $a\ge1$ and $c_{0b}=0$ for $b\ge1$.
\end{enumerate}
\end{lemma}
\begin{proof}
The operators $K_0$, $M_{=i}$ and $K_{=j}$ are projections, and
$c_{00}=T(1,1)=\langle v,K_0v\rangle$. This gives (i), and (ii)
follows from $K_{=0}=K_0$. For (iii), $x^Mv=v$ since $Mv=0$, and
$K_0y^K=K_0$ since $K_0$ projects onto the kernel of $K$.
\end{proof}

The next lemma is the only place where the circuit enters the
induction. It bounds the coefficients $c_{ab}$ in the two wedges of
Figure~\ref{fig:wedges}.

\begin{lemma}[Mixed moments of different orders]\label{lem:mom}
Suppose $d\ge1$ and $\loc_{d-1,N}(r)\le E e^{-r/H}$ for every integer
$r\ge0$, with $H,E\ge1$. Then, for an absolute constant $C$,
\[
 |c_{ab}|\le E(CH)^{\max(a,b)}
 \qquad\text{whenever }\max(a,b)>h\min(a,b).
\]
\end{lemma}
\begin{proof}
Suppose first that $a>hb$ and $b\ge1$. Expanding
$\binom Ma=\sum_i\binom ia M_{=i}$ in \eqref{eq:c} and using
$M_{=i}^2=M_{=i}$ and $M_0v=v$ gives
\[
 |c_{ab}|\le\sum_{i=a}^N\binom ia\,
 \left|\left\langle M_{=i}K_0v,\,
 M_{=i}\binom Kb M_0v\right\rangle\right| .
\]
The first vector has norm at most one. For the second,
$\norm{M_{=i}X}\le\norm{M_{\ge i}X}$ and \eqref{eq:bin} give
$\norm{M_{=i}\binom Kb M_0}\le(36N)^b\loc_{d-1,N}(i)
\le(36N)^bEe^{-i/H}$. Hence
\[
 |c_{ab}|\le (36N)^b E\sum_{i=a}^N\binom ia e^{-i/H}.
\]
Each summand is at most $(e i/a)^a e^{-i/H}\le H^a$, by maximizing
over real $i$ at $i=aH$, and there are at most $N+1$ summands. Since
$a>bL$ and $a\ge L$, we have $(N+1)(36N)^b\le e^{4a}$, and therefore
$|c_{ab}|\le E(e^4H)^a$.

Suppose next that $b>ha$ and $a\ge1$. Expanding
$\binom Kb=\sum_j\binom jb K_{=j}$ and using $K_{=j}^2=K_{=j}$ gives
\[
 |c_{ab}|\le\sum_{j=b}^N\binom jb\,
 \left|\left\langle K_{=j}\binom Ma K_0v,\,K_{=j}v\right\rangle\right|
 \le\sum_{j=b}^N\binom jb\left\|K_{=j}\binom Ma K_0\right\| .
\]
Conjugation by $U$ turns each of these norms into a localization norm
for the inverse circuit,
\[
 \left\|K_{=j}\binom Ma K_0\right\|
 =\left\|D_{=j}\binom{U M U^\dagger}{a}D_0\right\|
 \le (36N)^a\loc_{d-1,N}(j).
\]
This is \eqref{eq:bin} for $U^\dagger$ with input count $D$ and
output count $M$. The depth-$(d-1)$ prefix of $U^\dagger$ is the
inverse of $U$ with its first layer removed. The same summation, with
$a$ and $b$ exchanged, gives $|c_{ab}|\le E(e^4H)^b$.

Finally, if $\min(a,b)=0<\max(a,b)$, then $c_{ab}=0$ by
Lemma~\ref{lem:T}(iii).
\end{proof}

\subsection{The analytic input and the induction}\label{sec:induction}

The remaining step is a statement about polynomials. It does not
involve circuits. Its hypotheses are the two kinds of information
that we have about the transform of $T$: Gaussian growth on the real
plane, and coefficient bounds on the two wedges of
Figure~\ref{fig:wedges}. Its conclusion is a growth bound when the
first variable is complex.

\begin{theorem}[Complex growth from real growth and off-diagonal
coefficients]\label{thm:poly}
For every $p_A>4$ there are constants $C$ and $N_0$,
depending only on $p_A$, with the following property. Let $N\ge N_0$,
$L=\log(10N)$ and $h=\lceil L\rceil$, and let
$P(s,t)=\sum_{k,l=0}^{2N}a_{kl}s^kt^l$ have complex coefficients.
Suppose $E,\chi\ge1$ and
\begin{align}
 |P(s,t)|&\le E e^{(s^2+t^2)/2} &&(s,t\in\R),\label{eq:real}\\
 |a_{kl}|&\le E(\chi/\sqrt j)^j
 &&(j=\max(k,l)>h\min(k,l)).\label{eq:outside}
\end{align}
Set $A=\chi^2 L^{p_A}$. Then
for all $s\in\C$ and all real $t$,
\begin{equation}\label{eq:complex}
 |P(s,t)|\le E\exp\!\left(2L^2+t^2/2+C A|st|+C A^2 |s|^2\right).
\end{equation}
\end{theorem}

\begin{proof}[Proof of Theorem~\ref{thm:width} assuming
Theorem~\ref{thm:poly}]
The base case $d=1$ follows from Lemma~\ref{lem:one}, provided $C_0$
is at least the constant there. Let $d\ge2$, $H=H_{d-1}$, and
$E=e^{3L^2}$, so that $\loc_{d-1,N}(r)\le Ee^{-r/H}$ by induction. It
suffices to bound $\norm{M_{\ge r}K_0v}$ for a unit vector
$v\in\ran M_0$. We use Theorem~\ref{thm:poly} with $p_A=9/2$, so that
$A=\chi^2L^{9/2}$, and we take $N_0$ at least the threshold of that
theorem for this value of $p_A$. Apply the transform
\begin{equation}\label{eq:transform}
 P(s,t)=\sum_{a,b=0}^N\frac{c_{ab}}{a!\,b!}s^{2a}t^{2b}
 =\sum_{i,j=0}^N T_{ij}\Lag_i(s^2)\Lag_j(t^2),\qquad
 \Lag_i(x)=\sum_{a=0}^i\binom ia\frac{(-x)^a}{a!}.
\end{equation}
The identity follows by expanding the monomials in \eqref{eq:T} at
$(1,1)$. We verify the two hypotheses of Theorem~\ref{thm:poly} and
then invert the transform.

\paragraph{Gaussian growth.}
For $x\ge0$ the Laguerre polynomials satisfy
$|\Lag_i(x)|\le(i+1)e^{x/2}$. Indeed, summing the binomial expansion
gives
\[
 \sum_{i\ge0}\Lag_i(x)z^i=\frac{1}{1-z}
 \exp\!\left(-\frac{xz}{1-z}\right)\qquad (|z|<1).
\]
The exponential has modulus at most $e^{x/2}$, since
$\Re(z/(1-z))>-1/2$. Cauchy's coefficient estimate as the radius
increases to one gives the same bound on its coefficients.
Multiplication by $(1-z)^{-1}$ takes partial sums.
Thus $|T_{ij}|\le1$ and $(N+1)^4\le E$ imply \eqref{eq:real}.

\paragraph{Off-diagonal coefficients.}
By Lemma~\ref{lem:mom}, for $a>hb$,
\[
 \frac{|c_{ab}|}{a!\,b!}\le E(C e H/a)^a
 \le E(\chi/\sqrt{2a})^{2a}
\]
with $\chi=C_1\sqrt H$ for a sufficiently large absolute $C_1$.
The bound for $b>ha$ follows in the same way. Odd powers are absent,
so \eqref{eq:outside} holds.

\paragraph{Inversion.}
The two factorials in \eqref{eq:transform} are undone by integration.
For $u>0$,
\begin{equation}\label{eq:invert}
 T(1+u,0)=\int_0^\infty\int_0^\infty
 e^{-x-y}P(\ii\sqrt{ux},\sqrt y)\,dx\,dy .
\end{equation}
In fact each term integrates to $c_{ab}(-u)^a$ since
$\int_0^\infty e^{-x}x^a\,dx=a!$, and
$\sum_{a,b}c_{ab}(-u)^a=T(1+u,0)$ by \eqref{eq:c}. The sums are
finite. Choose $u=c_\ast/A^2$ with $c_\ast>0$ a small absolute constant.
Then
$C A\sqrt{uxy}+C A^2 u x\le x/2+y/4$ by $2\sqrt{xy}\le x+y$.
Theorem~\ref{thm:poly}, \eqref{eq:invert} and
Lemma~\ref{lem:T}(ii) now give
\[
 \sum_{i=0}^N (1+u)^i\norm{M_{=i} K_0v}^2
 \le e^{5L^2}\int_0^\infty\int_0^\infty e^{-x/2-y/4}\,dx\,dy
 =8e^{5L^2}.
\]
All terms on the left are nonnegative. Restricting to $i\ge r$,
taking square roots, and using $\log(1+u)\ge u/2$ give
\[
 \norm{M_{\ge r}K_0v}
 \le\sqrt8\,e^{(5/2)L^2-ru/4}
 \le \exp\!\left(3L^2-\frac{r}{C_0H^2L^{9}}\right)
\]
for a sufficiently large absolute $C_0$, because
$A^2=C_1^4H^2L^{9}$. The same $C_0$ works at every depth. The prefactor
also reproduces itself: the induction hypothesis contributes $3L^2$ to
the exponent and Theorem~\ref{thm:poly} contributes $2L^2$, and the
square root halves their sum. This is why the bound is uniform in the
depth. Taking the
supremum proves the theorem.
\end{proof}

\section{Proof of the polynomial estimate}\label{sec:analytic}

We prove Theorem~\ref{thm:poly}. The argument is a bootstrap with two
uses of the maximum principle. We postulate bounds on the rows
$P_k(t)=[s^k]P(s,t)$ for real $t$ and on individual coefficients, with
an unknown common multiplier $F$.
\begin{itemize}
\item Lemma~\ref{lem:pre} converts the postulated bounds into a growth
bound for $P(s,t)$ with $s$ complex.
\item Lemma~\ref{lem:strict} varies $s$ while keeping $t$ real, and
improves the row bounds by a factor $e^{-c(J+k/L)}$, where
$J=\log(F/E)$.
\item Lemma~\ref{lem:transfer} varies $t$ in an annulus, and turns
this into an improvement of the coefficient bounds by a factor $1/2$.
\end{itemize}
The same reasoning applies to the transpose $P(t,s)$, so the
multiplier cannot be large. 

\subsection{Admissible exponents}\label{sec:ledger}

The proof involves seven numerical exponents. Five are powers of $L$:
\begin{equation}\label{eq:exponents}
 A=\chi^2L^{p_A},\qquad B=\chi L^{p_B},\qquad
 \tau_k^-=L^{-p_-}\tau_k,\qquad \tau_k^+=\tfrac14L^{p_+}\tau_k,\qquad
 R=L^{p_R}r .
\end{equation}
Here $\tau_k=\sqrt k/B$ is the natural scale of the $k$th row,
$\tau_k^\pm$ are the radii of the annulus in
Lemma~\ref{lem:transfer}, and $r$ and $R$ are the two radii in
Lemma~\ref{lem:strict}. The other two exponents are the orders $\nu$
and $\sigma$ of the harmonic majorants in those two lemmas. We call
$(p_A,p_B,p_-,p_+,p_R,\nu,\sigma)$ \emph{admissible} if $p_->0$,
$1<\nu<2$, $0<\sigma<1$, and
\begin{align}
 p_R(\nu-1)&>1, \tag{L1}\\
 2p_A&>2+4p_B+2p_-+p_R(2-\nu), \tag{L2}\\
 p_A&>\tfrac12+2p_B+p_-, \tag{L3}\\
 p_+&\le p_B+\tfrac12, \tag{L4}\\
 p_+\sigma&>2. \tag{L5}
\end{align}
Conditions (L1) and (L2) are used in the proof of
Lemma~\ref{lem:strict}, and (L3)--(L5) in the proof of
Lemma~\ref{lem:transfer}.

\begin{lemma}[Admissible exponents]\label{lem:admissible}
Admissible exponents satisfy $p_B>3/2$ and $p_A>4$. Conversely, for
every $p_A>4$ there are admissible exponents with this value of $p_A$.
\end{lemma}
\begin{proof}
By (L4), (L5) and $\sigma<1$ we have $p_B\ge p_+-1/2>3/2$. Then (L2),
with $p_->0$ and $\nu<2$, gives $2p_A>2+6=8$. Conversely, let
$p_A>4$, put $\eps=\min(p_A-4,1)$, and take
\[
 p_B=\tfrac32+\tfrac\eps8,\qquad p_-=\tfrac\eps8,\qquad
 p_+=2+\tfrac\eps8,\qquad p_R=2,\qquad \nu=2-\tfrac\eps8,\qquad
 \sigma=1-\tfrac\eps{32}.
\]
Then (L1) reads $2-\eps/4>1$. The right side of (L2) equals $8+\eps$,
which is less than $8+2\eps\le2p_A$. The right side of (L3) equals
$7/2+3\eps/8<4+\eps\le p_A$. Condition (L4) holds with equality, and
(L5) holds because
$(2+\eps/8)(1-\eps/32)=2+\eps/16-\eps^2/256>2$.
\end{proof}

For the rest of this section we fix $p_A>4$ and admissible exponents
with this value of $p_A$. The polynomial $P$ and the numbers $E$ and
$\chi$ are as in Theorem~\ref{thm:poly}, the scales $A$ and $B$ are
given by \eqref{eq:exponents}, and $N$ is sufficiently large in terms
of the exponents. The letters $C$ and $c$ denote positive constants
that depend only on the exponents. All $o(\cdot)$ and $O(\cdot)$ terms
are uniform in $E$ and $\chi$ and in the indices and variables that
occur. We use freely that $p_B>3/2$, so that $B\ge L^{3/2}$, and that
$p_A>p_B+p_-+1/2$ by (L3). In particular $hB^2\le A^2$. The letters $r$ and $R$
denote radii in this section. The threshold $r$ of the other sections
does not occur here.

\subsection{Scales and the bootstrap hypothesis}

Set $\rho=L/(L+1)$, so that $1/\rho=1+1/L$. For $1\le k\le2N$ define
\begin{equation}\label{eq:scales}
 A_k=A(2N/k)^{1/L},\qquad
 m_k=\bigl(e^{1/\rho}A_k/k\bigr)^k,\qquad
 \tau_k=\sqrt{k}/B,
\end{equation}
and let $\tau_k^\pm$ be as in \eqref{eq:exponents}. The scale $A_k$
varies only between $A$ and $eA$. The degree bound of
Theorem~\ref{thm:poly} enters here: $k\le2N$ gives $A_k\ge A$, and
$(2N)^{1/L}\le e$ gives $A_k\le eA$. The benefit of this variation is
seen by taking the maximum over real orders. With
$W(x)=\rho^{-1}(A(2N)^{1/L}x)^\rho$ we have
\begin{equation}\label{eq:envelope}
 m_k x^k\le e^{W(x)}\quad(x\ge0),\qquad
 W(k/A_k)=k/\rho=\log\bigl(m_k(k/A_k)^k\bigr).
\end{equation}
Indeed, $A_k/k=A(2N)^{1/L}/k^{1/\rho}$, and for $x>0$ the maximum of
$y\log(e^{1/\rho} A(2N)^{1/L}x/y^{1/\rho})$ over real $y>0$ occurs at
$y=(A(2N)^{1/L}x)^\rho$, where it equals $W(x)$. The strict
inequality $\rho<1$ will be essential.

Let $F$ be the least number at least $E e^{L^2}$ for which the
following bounds hold for $P$ and for its transpose, for all $k$ with
$1\le k\le 2N$:
\begin{align}
 |P_k(t)|&\le F e^{t^2/2}m_k |t|^k
 &&(t\in\R,\ |t|\ge \tau_k^-),\label{eq:row}\\
 |a_{kl}|&\le F m_k\tau_k^{-(l-k)}
 &&(k\le l\le \min(hk,2N)).\label{eq:coefficient}
\end{align}
The restriction away from zero in \eqref{eq:row} allows lower powers
of $t$ in a row. The ratios defining $F$ are bounded, since each row
is a polynomial and is divided by a Gaussian growing at infinity, so
$F$ is finite. We write
\[
 J=\log(F/E)\ge L^2 .
\]
We will show that both inequalities hold with $F/2$ on their right
sides. Minimality will then force $F=E e^{L^2}$.

\paragraph{The role of the scales.}
At $|t|=\tau_k$, \eqref{eq:coefficient} bounds each term with
$k\le l\le hk$ by $F m_k\tau_k^k$, the scale of the row bound
before the Gaussian factor. Below this scale, the coefficient bounds
control the terms with $l\ge k$. For $l<k$ the transposed bounds
leave an extra power of $|s|$. The preliminary estimate below
collects these powers into a quadratic error $O(hB^2|s|^2)$. We need
$A$ large enough to make that error negligible on the circle used for
the row estimate, which is (L2). We also need $B$ large enough that
the coefficient estimates for $l>hk$ remain effective out to the outer
circle $|t|=\tau_k^+$ of the annulus, which is (L4), and that circle
must be far enough out for the annulus argument, which is (L5). These
two requirements force $p_B>3/2$, and with (L2) they force $p_A>4$.

\begin{lemma}[Preliminary growth bound]\label{lem:pre}
For all $s\in\C$ and all $t\in\R$,
\begin{equation}\label{eq:pre}
 \log|P(s,t)|\le \log F+t^2/2+C L+W(|st|)+C h B^2 |s|^2 .
\end{equation}
We use $\log 0=-\infty$.
\end{lemma}
\begin{proof}
The row of order zero is covered by \eqref{eq:real} at $s=0$.
For rows satisfying the lower bound $|t|\ge\tau_k^-$ in
\eqref{eq:row}, use \eqref{eq:envelope} directly on $s^kP_k(t)$. In
each remaining row $|t|<\tau_k^-\le\tau_k$. We bound the terms
$a_{kl}s^kt^l$ of such a row in four ranges.

\begin{itemize}
\item If $k\le l\le hk$, the modulus is at most
$F m_k |st|^k (|t|/\tau_k)^{l-k}\le F e^{W(|st|)}$ by
\eqref{eq:coefficient} and \eqref{eq:envelope}.
\item If $l<k\le hl$, the transposed coefficient bound
$|a_{kl}|\le Fm_l\tau_l^{-(k-l)}$ gives
\[
 |a_{kl}s^kt^l|\le F e^{W(|st|)}
       (B|s|/\sqrt l)^{k-l}\le
       F\exp\!\left(W(|st|)+C h B^2 |s|^2\right).
\]
Here $k-l<hl$ and $l\log_+(x/\sqrt l)\le x^2/(2e)$ by maximization,
where $\log_+ x=\max(0,\log x)$ and $\log_+0=0$.
\item If $k>hl$, then $|t|^l\le k^{l/2}\le e^k$ since $\log k\le L$.
By \eqref{eq:outside} the modulus is at most
$E(e\chi|s|/\sqrt k)^k\le E\exp(C\chi^2|s|^2)$.
\item If $l>hk$, then
$\chi|t|/\sqrt l\le L^{-p_--p_B}h^{-1/2}\le L^{-2}$, so
$(\chi|t|/\sqrt l)^l\le k^{-k/2}$. By \eqref{eq:outside} the modulus
is at most $E(|s|/\sqrt k)^k\le E\exp(C|s|^2)$.
\end{itemize}
Since $E\le F$ and $\chi^2\le hB^2$, each term in these four cases is
at most $F\exp(W(|st|)+ChB^2|s|^2)$. Including a factor $e^{t^2/2}$
also bounds the zero row and each row estimated as a whole by
\eqref{eq:row}. Summing at most $(2N+1)^2$ such bounds costs $O(L)$
in the logarithm.
\end{proof}

\subsection{Harmonic comparison in overlapping quadrants}\label{sec:quadrants}

We use the maximum principle in the following form. Let $\Omega$ be a
bounded domain in $\C$, let $f$ be upper semicontinuous on the closure
of $\Omega$ and subharmonic in $\Omega$, and let $\Psi$ be harmonic in
$\Omega$. If
\[
 \limsup_{z\to\zeta,\ z\in\Omega}\bigl(f(z)-\Psi(z)\bigr)\le0
 \qquad\text{for every boundary point }\zeta,
\]
then $f\le\Psi$ in $\Omega$. At a boundary point where $\Psi$ extends
continuously, the condition follows from $f(\zeta)\le\Psi(\zeta)$. Our
majorants in a sector are continuous on its closure except at the
corner $0$. There we use that $f(0)\le0$ and that the majorant is
nonnegative. For a holomorphic function $g\not\equiv0$, the function
$\log|g|$ is subharmonic and upper semicontinuous, with the value
$-\infty$ at the zeros of $g$.

We describe the comparison functions explicitly. On a sector
$|\theta-\theta_*|\le\alpha$ with $z=u e^{\ii\theta}$ and
$0<\nu\alpha<\pi/2$, each function
\begin{equation}\label{eq:barrier}
 \left(\frac{u}{R}\right)^{\pm\nu}
 \frac{\cos(\nu(\theta-\theta_*))}{\cos(\nu\alpha)}
\end{equation}
is positive and harmonic away from zero, and is between one and
$1/\cos(\nu\alpha)$ times its radial factor. This follows either
from the polar Laplacian or by taking real parts of powers of $z$.
We use these functions to account for the circular boundaries of
sectors and of an annulus.

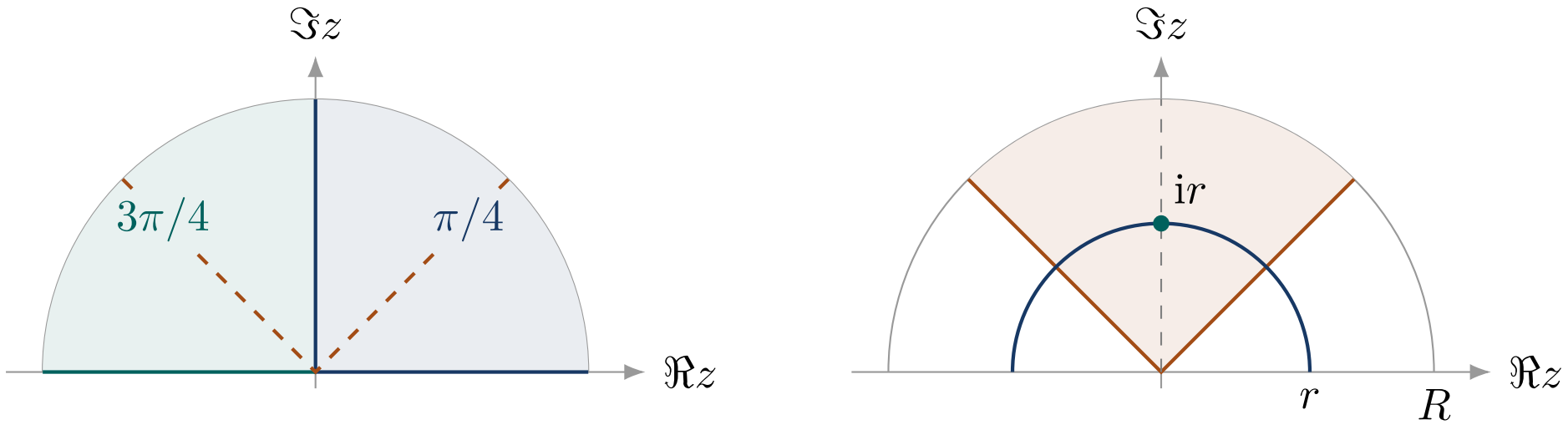
\begin{figure}[t]
\centering
\begin{tikzpicture}[scale=1.08,>=Latex,font=\small]
\foreach \x in {0,6.2}{
 \begin{scope}[shift={(\x,0)}]
 \draw[->,gray!80] (-2.27,0)--(2.42,0) node[right,text=black] {$\Re z$};
 \draw[->,gray!80] (0,-.12)--(0,2.32) node[above,text=black] {$\Im z$};
 \draw[thin,gray!80] (2,0) arc (0:180:2);
 \end{scope}}
\begin{scope}
 \fill[ink!9] (0,0)--(2,0) arc(0:90:2)--cycle;
 \fill[sea!9] (0,0)--(0,2) arc(90:180:2)--cycle;
 \draw[ink,thick] (2,0)--(0,0)--(0,2);
 \draw[sea,thick] (0,0)--(-2,0);
 \draw[ochre,dashed,thick] (135:2)--(0,0)--(45:2);
 \node[ink,fill=ink!9,inner sep=1pt] at (1.12,1.12) {$\pi/4$};
 \node[sea,fill=sea!9,inner sep=1pt] at (-1.12,1.12) {$3\pi/4$};
 \node[align=center] at (0,-.76) {(a) Compare on the two quadrants};
\end{scope}
\begin{scope}[shift={(6.2,0)}]
 \fill[ochre!10] (0,0)--(45:2) arc(45:135:2)--cycle;
 \draw[ochre,thick] (135:2)--(0,0)--(45:2);
 \draw[dashed,gray] (0,0)--(0,2);
 \draw[thick,ink] (1.09,0) arc(0:180:1.09);
 \fill[sea] (0,1.09) circle (1.7pt);
 \node[right,inner sep=2pt] at (.02,1.34) {$\ii r$};
 \node[below] at (1.09,0) {$r$};
 \node[below] at (2,0) {$R$};
 \node[align=center] at (0,-.76) {(b) Use the two bisectors as edges};
\end{scope}
\end{tikzpicture}
\caption{The two comparisons in the upper half of the $s$-plane, in
the proof of Lemma~\ref{lem:strict}. The dashed rays in (a) are the
bisectors $\theta=\pi/4$ and $\theta=3\pi/4$. The first comparison
bounds $f$ on the bisectors using the real and imaginary axes. The
second uses the bisectors as the edges of a new quadrant and improves
the bound on the imaginary axis itself. The radii are schematic.}
\label{fig:sectors}
\end{figure}

\begin{lemma}[Strict improvement for a real row]\label{lem:strict}
There is a constant $c>0$ such that, for all $k$ with $1\le k\le2N$
and all real $t$ with $|t|\ge\tau_k^-$,
\begin{equation}\label{eq:strict}
 |P_k(t)|\le F e^{t^2/2}m_k |t|^k \exp(-c(J+k/L)).
\end{equation}
The same holds for the transpose of $P$.
\end{lemma}
\begin{proof}
Take
\[
 r=\frac{k}{A_k|t|},\qquad R=L^{p_R}r,\qquad
 w(u)=W(u|t|)=\frac{k}{\rho}\Bigl(\frac ur\Bigr)^{\rho}.
\]
The circle of radius $r$ realizes equality in \eqref{eq:envelope}.
We seek a strict improvement on this circle over the majorant
$J+w(r)$ for
\[
 f(z)=\log|P(z,t)|-\log E-t^2/2 .
\]
If $P(\cdot,t)$ is identically zero the result is immediate. Otherwise
$f$ is subharmonic, and \eqref{eq:pre} and \eqref{eq:real} give, for
$u=|z|\le R$,
\begin{equation}\label{eq:disk}
 f(z)\le J+w(u)+C L+C h B^2u^2,\qquad
 f(z)\le u^2/2\quad(z\text{ real}).
\end{equation}

\paragraph{The error majorant.}
Put
\[
 \Gamma=J+w(R)+hB^2R^2,\qquad
 \mathcal E(u)=L+\Gamma\,(u/R)^\nu.
\]
In a quadrant $|\theta-\theta_*|\le\pi/4$ and for a constant $C'$,
the function
\[
 \Psi_{C'}(ue^{\ii\theta})=C'\Bigl(L+\Gamma\,(u/R)^\nu\,
 \frac{\cos(\nu(\theta-\theta_*))}{\cos(\nu\pi/4)}\Bigr)
\]
is harmonic by \eqref{eq:barrier}, since $\nu\pi/4<\pi/2$, and it lies
between $C'\mathcal E(u)$ and $C'\mathcal E(u)/\cos(\nu\pi/4)$. For
$u\le R$ we have $hB^2u^2\le hB^2R^2(u/R)^\nu$, because $\nu<2$. Hence
a suitable $\Psi_{C'}$ dominates the errors $CL+ChB^2u^2$ in
\eqref{eq:disk} and the bound $u^2/2$ on the real axis, and at $u=R$
it dominates the entire first bound in \eqref{eq:disk}. We need only
two such comparisons, so the constants stay under control. At the
radius of interest, $(r/R)^\nu=L^{-p_R\nu}$ and
$w(R)\le2kL^{p_R}$, so
\begin{equation}\label{eq:err}
 \mathcal E(r)\le L+\frac JL+2kL^{-p_R(\nu-1)}
 +hB^2r^2L^{p_R(2-\nu)}=o(J+k/L).
\end{equation}
Indeed, $L=o(J)$ because $J\ge L^2$, and the third term is $o(k/L)$ by
(L1). For the fourth, $r\le BL^{p_-}\sqrt k/A$ because
$|t|\ge\tau_k^-$ and $A_k\ge A$. Since $B^4/A^2=L^{4p_B-2p_A}$, the
fourth term is at most
$(h/L)\,k\,L^{1+4p_B+2p_-+p_R(2-\nu)-2p_A}$, which is $o(k/L)$ by
(L2).

\paragraph{First comparison.}
Work in the upper half-plane, as in Figure~\ref{fig:sectors}.
In the first quadrant the harmonic function
\[
 \frac{2J\theta}{\pi}
   +w(u)\frac{\sin(\rho\theta)}{\sin(\rho\pi/2)}
\]
has boundary values zero on the positive real ray and $J+w(u)$
on the positive imaginary ray. Adding the error majorant just
described and using the maximum principle yields
\begin{equation}\label{eq:first}
 f(u e^{\ii\theta})\le
 \frac{2J\theta}{\pi}
 +w(u)\frac{\sin(\rho\theta)}{\sin(\rho\pi/2)}
 +O(\mathcal E(u))\qquad(0\le\theta\le\pi/2).
\end{equation}
At the origin the boundary comparison follows from $f(0)\le0$
and upper semicontinuity, since the displayed harmonic terms are
nonnegative. The second quadrant has the same estimate with
$\pi-\theta$ in place of $\theta$. In particular the upper bound on
both bisectors, at angles $\pi/4$ and $3\pi/4$, is
\begin{equation}\label{eq:bisect}
 J/2+\frac{w(u)}{2\cos(\rho\pi/4)}+O(\mathcal E(u)).
\end{equation}
This also bounds $f$ on the two outer sectors adjoining the real
axis.

\paragraph{Second comparison.}
Use these bisectors as the edges of a new quadrant. The main terms
of \eqref{eq:bisect} extend harmonically from its edges as
\[
 J/2+w(u)\frac{\cos(\rho(\theta-\pi/2))}{2\cos^2(\rho\pi/4)}.
\]
A new error majorant of the same form covers the previous errors on
the two rays and \eqref{eq:disk} on the outer arc. Thus throughout
the central quadrant,
\[
 f(u e^{\ii\theta})\le J/2+
 \frac{w(u)}{1+\cos(\rho\pi/2)}+O(\mathcal E(u)).
\]
The denominator exceeds one by $\Omega(1/L)$, since
$1-\rho=1/(L+1)$. This is the gain that would vanish at $\rho=1$.
On the outer sectors $1/(2\cos(\rho\pi/4))\le1/\sqrt2$.
Reflecting the comparisons into the lower half-plane and using
\eqref{eq:err} and $w(r)=k/\rho$ at $u=r$ gives
\[
 \max_{|z|=r} f(z)\le J+k/\rho-c(J+k/L).
\]
Reflection here applies to the majorants. No symmetry of $P$ is
needed. Cauchy's estimate, together with
$e^{k/\rho}r^{-k}=m_k|t|^k$, proves \eqref{eq:strict}.
\end{proof}

\subsection{From a row to its coefficients}

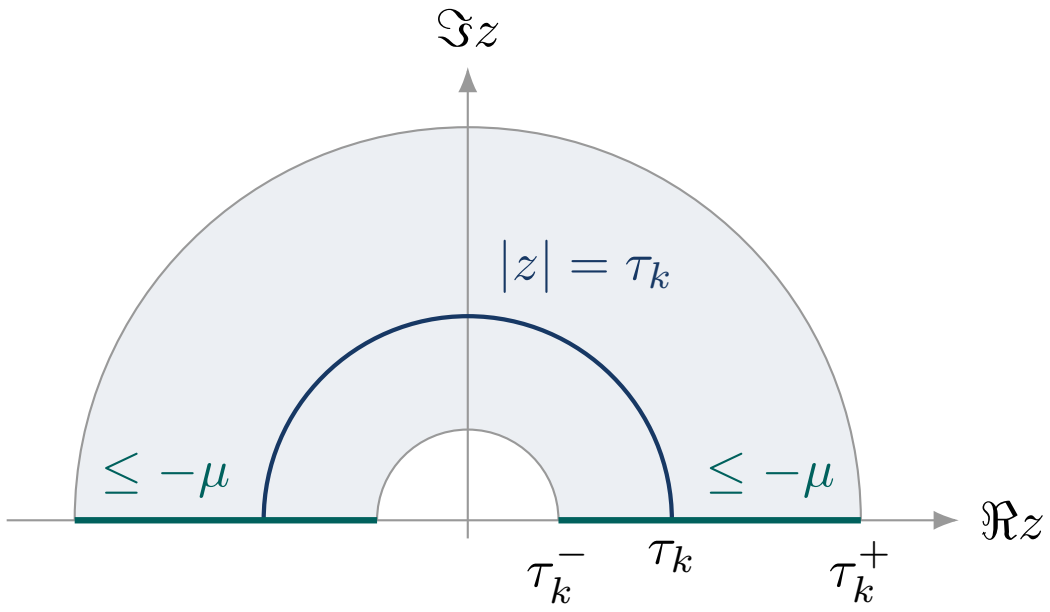
\begin{figure}[t]
\centering
\begin{tikzpicture}[scale=1.0,>=Latex,font=\small]
 \fill[ink!8] (2.6,0) arc (0:180:2.6) -- (-0.6,0) arc (180:0:0.6)
      -- cycle;
 \draw[->,gray!80] (-3.05,0)--(3.25,0) node[right,text=black] {$\Re z$};
 \draw[->,gray!80] (0,-.12)--(0,3.0) node[above,text=black] {$\Im z$};
 \draw[thin,gray!80] (2.6,0) arc (0:180:2.6);
 \draw[thin,gray!80] (0.6,0) arc (0:180:0.6);
 \draw[thick,ink] (1.35,0) arc (0:180:1.35);
 \draw[sea,very thick] (0.6,0)--(2.6,0);
 \draw[sea,very thick] (-0.6,0)--(-2.6,0);
 \node[below] at (0.6,0) {$\tau_k^-$};
 \node[below] at (1.35,0) {$\tau_k$};
 \node[below] at (2.6,0) {$\tau_k^+$};
 \node[sea,above] at (2.0,0.02) {$\le-\mu$};
 \node[sea,above] at (-2.0,0.02) {$\le-\mu$};
 \node[ink,right] at (0.06,1.68) {$|z|=\tau_k$};
\end{tikzpicture}
\caption{The upper half-annulus in the proof of
Lemma~\ref{lem:transfer}. On the two real segments $\log|\phi|\le
-\mu$ by \eqref{eq:slit}. On the inner and outer semicircles only
the weaker bounds \eqref{eq:inner} and \eqref{eq:outer} hold. Their
influence at the circle $|z|=\tau_k$, from which the coefficients are
recovered, is small. The radii are schematic.}
\label{fig:annulus}
\end{figure}

Bound \eqref{eq:strict} is available on the real axis. We need a
bound on a circle of radius $\tau_k$ to recover the coefficients.
Dividing by $z^k$ introduces a possible pole at zero, so we work in
the annulus $\tau_k^-\le|z|\le\tau_k^+$ (Figure~\ref{fig:annulus}).
Its outer radius must be large enough that the cost of the high
powers of $z$ has little effect at $\tau_k$.

\begin{lemma}[From rows to coefficients]\label{lem:transfer}
For all $k$ and $l$ with $1\le k\le l\le\min(hk,2N)$,
\[
 |a_{kl}|\le \tfrac12 F m_k\tau_k^{-(l-k)} .
\]
The same holds for the transpose of $P$.
\end{lemma}
\begin{proof}
The claim is immediate if $P_k\equiv0$. Otherwise write
$\tau=\tau_k$ and $\tau^\pm=\tau_k^\pm$, and set
\[
 \phi(z)=\frac{e^{-z^2/2}P_k(z)}{F m_k z^k}.
\]
The Gaussian factor cancels the real-axis growth in
\eqref{eq:strict}. Writing $\mu=c(J+k/L)$ for the gain in that
bound, we have
\begin{equation}\label{eq:slit}
 \log|\phi(z)|\le-\mu\qquad(z\in\R,\ \tau^-\le|z|\le \tau^+).
\end{equation}
On the two circular boundaries we claim that
\begin{align}
 \log|\phi(z)|&\le C L+(\tau^-)^2/2 &&(|z|=\tau^-),\label{eq:inner}\\
 \log|\phi(z)|&\le C(L+hk\log L)+(\tau^+)^2/2
 &&(|z|=\tau^+).\label{eq:outer}
\end{align}

\paragraph{Circular bounds.}
Consider a term $a_{kl}z^l$ of $P_k(z)$ divided by $F m_k z^k$.
Write $u=|z|\in[\tau^-,\tau^+]$. If $k\le l\le hk$, its modulus is at
most $(u/\tau)^{l-k}$ by \eqref{eq:coefficient}. This is at most one
on the inner circle and at most $L^{p_+hk}=\exp(O(hk\log L))$ on the
outer circle. All other terms have normalized modulus at most one on
both circles, as follows.

\begin{itemize}
\item For $l<k\le hl$, use the transpose of \eqref{eq:coefficient}.
Extending the definition \eqref{eq:scales} to positive real $y$,
the function $\log m_y$ is concave with derivative
$\log(A(2N)^{1/L}/y^{1/\rho})$. Its tangent at $k$ gives
$m_l/m_k\le(k/A_k)^{k-l}$. Since $u\ge\tau^-$, the normalized modulus
is at most
\[
 \left(\frac{kB}{A_k\sqrt l\,u}\right)^{k-l}
 \le\left(\frac{L^{p_-}\sqrt h\,B^2}{A}\right)^{k-l}\le1
\]
by (L3).
\item For $k>hl$, note that $\tau^+\le\sqrt{kL}/4$ by (L4), so
$u^l\le e^k$. Also
$m_k u^k\ge(A/(B L^{p_-}\sqrt k))^k$.
By \eqref{eq:outside} the ratio is at most
$(e\chi B L^{p_-}/A)^k\le1$, because $p_A>p_B+p_-$.
\item For $l>hk$, condition (L4) gives $\chi\tau^+/\sqrt l\le1/4$.
Thus $(\chi u/\sqrt l)^l\le4^{-l}\le k^{-k/2}\le m_k u^k$.
Apply \eqref{eq:outside} once more.
\end{itemize}
Summing the $2N+1$ terms and restoring the Gaussian gives
\eqref{eq:inner} and \eqref{eq:outer}.

\paragraph{Comparison on the upper half-annulus.}
Let $\theta=\arg z\in[0,\pi]$, and put
\[
 \omega_-(z)=\Bigl(\frac{\tau^-}{u}\Bigr)^{\sigma}
 \frac{\cos(\sigma(\theta-\pi/2))}{\cos(\sigma\pi/2)},\qquad
 \omega_+(z)=\Bigl(\frac{u}{\tau^+}\Bigr)^{\sigma}
 \frac{\cos(\sigma(\theta-\pi/2))}{\cos(\sigma\pi/2)}.
\]
These are instances of \eqref{eq:barrier} for the upper half-plane,
with $\sigma<1$. They are positive and harmonic, and they are at
least one on the inner and the outer semicircle respectively. The
function $\log|\phi|$ is subharmonic in the half-annulus. By
\eqref{eq:slit}--\eqref{eq:outer} the maximum principle implies
\[
 \log|\phi|\le -\mu+\bigl(\mu+CL+(\tau^-)^2/2\bigr)\omega_-+
       \bigl(\mu+C(L+hk\log L)+(\tau^+)^2/2\bigr)\omega_+ .
\]
Reflect the majorants for the lower half. At $u=\tau$ we have
\[
 \omega_-=O(L^{-p_-\sigma}),\qquad \omega_+=O(L^{-p_+\sigma}),\qquad
 (\tau^-)^2\le k L^{-3},\qquad (\tau^+)^2\le kL/16 ,
\]
the last two because $B\ge L^{3/2}$ and by (L4). Since
$\mu\ge c(L^2+k/L)$, the sum of the positive terms divided by
$\mu$ is
\[
 O\bigl(L^{-p_-\sigma}+L^{-1}+L^{2-p_+\sigma}\log L\bigr)=o(1),
\]
by $p_->0$ and (L5). In particular the outer boundary contributes
$o(\mu)$ even after paying for all $hk$ powers in \eqref{eq:outer}.
On the circle $|z|=\tau$, undoing the Gaussian costs at most
$\tau^2/2\le k/(2L^{3})=o(\mu)$ in the logarithm. It follows that
\[
 \max_{|z|=\tau}|P_k(z)|\le Fm_k\tau^k e^{-\mu/2}.
\]
Cauchy's estimate and $\mu\ge c L^2$ give the result.
\end{proof}

\begin{proof}[Conclusion of the proof of Theorem~\ref{thm:poly}]
Lemmas~\ref{lem:strict} and~\ref{lem:transfer} improve both defining
inequalities for $F$, for $P$ and for its transpose, by a factor of
at least two. Therefore $\max(E e^{L^2},F/2)$ is admissible in the
definition of $F$, and $F=E e^{L^2}$. In \eqref{eq:pre} use
$W(x)\le C(1+Ax)$, which follows from $(2N)^{1/L}\le e$ and
$\rho<1$, and use $hB^2\le A^2$. Absorb $CL+O(1)$ into $L^2$. This
gives \eqref{eq:complex}.
\end{proof}

\section{Removing the dependence on width}\label{sec:size}

Two features of Theorem~\ref{thm:width} still differ from
Theorem~\ref{thm:gate}. There is a prefactor, and the decay length
depends on the total number of sites. We address them separately.

\begin{lemma}[Tensor powers]\label{lem:tensor}
For every fixed $d\ge0$ there exists $\kappa'_d>0$ such that for all
$N\ge1$ and $r\ge1$,
\[
 \loc_{d,N}(r)\le \exp(-\kappa'_d r/\ell(N)^{q_d}).
\]
\end{lemma}
\begin{proof}
Depth zero is the last assertion of Corollary~\ref{cor:all}, since
$q_0=0$. Let $d\ge1$. Fix a circuit of depth at most $d$ on $N$ sites,
tests, and a unit vector $v\in\ran M_0$. Take $N$ disjoint copies of
the circuit, with the same tests on every copy. This is a circuit of
depth at most $d$ on $N^2$ sites. Its zero projections are
$M_0^{\otimes N}$ and $K_0^{\otimes N}$, and $v^{\otimes N}$ lies in
the range of the former. If every copy has at least $r$ failed input
tests, then at least $Nr$ tests fail in total, so
$M_{\ge r}^{\otimes N}$ is dominated by the spectral projection of the
total count onto the eigenvalues at least $Nr$. With
$L'=\log(10N^2)$, Theorem~\ref{thm:width} on $N^2\ge N_0$ sites
therefore gives
\[
 \norm{M_{\ge r}K_0v}^N\le\loc_{d,N^2}(Nr)\le
 \exp\!\left(3(L')^2-\frac{Nr}{C_0^{2^d-1}(L')^{q_d}}\right).
\]
For fixed $d$ there is $N_1\ge N_0$ such that
$6\,C_0^{2^d-1}(L')^{q_d+2}\le N$ for all $N\ge N_1$. For such $N$ the
positive term in the exponent is at most half the magnitude of the
negative term, for every $r\ge1$. Taking $N$th roots and the supremum
over circuits, tests and $v$ gives
\[
 \loc_{d,N}(r)\le
 \exp\!\left(-\frac{r}{2\,C_0^{2^d-1}(L')^{q_d}}\right)
 \qquad(N\ge N_1),
\]
and $L'\le2\log(10N)\le8\,\ell(N)$. For $N<N_1$ use
$\loc_{d,N}(r)\le\loc_{d,N_1}(r)$ and $\ell(N)\ge\log3$, and decrease
$\kappa'_d$ accordingly.
\end{proof}

Following Gretta and Joshi~\cite[Eq.~(6)]{GJ}, we group sites by gate
incidence (see also~\cite[Lemma~18]{KinSep} for a related grouping).
The incidence of a site is the list of gates containing it, one entry
per layer, with an idle symbol allowed. There are at most $(G+1)^d$
different lists. Merging the sites with the same list leaves each
gate in the form \eqref{eq:phase} (Section~\ref{sec:prelim}). However,
$r$ failures can all occur in one such group. The following random
refinement avoids this loss.

\begin{lemma}[Preserving a threshold under grouping]\label{lem:hash}
For every circuit of depth at most $d$ with $G$ gates, all tests, and
every integer $r\ge1$,
\[
 \norm{M_{\ge r}K_0M_0}\le
 \sqrt2\,\loc_{d,\,r^2(G+1)^d}(r).
\]
\end{lemma}
\begin{proof}
For a set $S$ of sites let
$\Pi_S=\bigotimes_{i\in S}(\id-\Pin_i)\otimes
\bigotimes_{i\notin S}\Pin_i$ be the projection onto the states in
which exactly the input tests in $S$ fail. These projections are
mutually orthogonal, and $M_{\ge r}=\sum_{|S|\ge r}\Pi_S$.

Independently color each site uniformly from $[r^2]$, and group the
sites by their incidence and color. Merge each group into one site
(Section~\ref{sec:prelim}), with the tensor product of the original
input tests as its input test, and likewise for the output. A group
passes its input test exactly when all of its sites do. Hence the new
input count $\widetilde M$ is the number of groups that contain a
failing site, its zero projection is still $M_0$, and $D_0$ and $K_0$
are unchanged as operators. All one-site unitaries remain one-site
unitaries on the grouped sites. There are at most $r^2(G+1)^d$ groups,
and we may pad with idle sites.

Fix $S$ with $|S|\ge r$ and choose $r$ of its elements. The
probability that two of them receive the same color is at most
$\binom r2/r^2<1/2$. Otherwise they lie in $r$ different groups, and
then $\Pi_S\preceq\widetilde M_{\ge r}$. For every coloring
$\widetilde M_{\ge r}$ is a sum of projections $\Pi_S$, so
\[
 M_{\ge r}\preceq 2\,\E\,\widetilde M_{\ge r}.
\]
For any unit vector $v$, each coloring gives
$\norm{\widetilde M_{\ge r}K_0M_0v}^2\le\loc_{d,\,r^2(G+1)^d}(r)^2$.
Evaluating the inequality on $K_0M_0v$ thus gives
$\norm{M_{\ge r}K_0M_0v}^2\le2\,\loc_{d,\,r^2(G+1)^d}(r)^2$.
Taking square roots and the supremum over $v$ proves the lemma.
\end{proof}

\begin{proof}[Proof of Theorem~\ref{thm:gate}]
Put $\lambda_d=\tfrac12\log(1+1/(2d+1))$, so that the weight in
\eqref{eq:all} is $e^{\lambda_dM}$. Since
$M_{\ge r}\preceq e^{-2\lambda_dr}e^{2\lambda_dM}$, the bound
\eqref{eq:all} gives
$\norm{M_{\ge r}K_0M_0}\le 9^G e^{-\lambda_d r}$.
For $r\ge2G\log(9)/\lambda_d$ this is at most $e^{-\lambda_d r/2}$.
Otherwise $G\ge1$ and $r=O_d(G)$, so
$\ell(r^2(G+1)^d)=O_d(\ell(G))$, and Lemmas~\ref{lem:hash}
and~\ref{lem:tensor} give the bound
$\sqrt2\exp(-c r/\ell(G)^{q_d})$
for some $c>0$ depending only on $d$. Combine this with
\eqref{eq:half} using $\min(1/2,\sqrt2 e^{-x})\le e^{-x/2}$ for
$x\ge0$. Since $\ell(G)\ge\log2$, a sufficiently small $\kappa_d$
serves in both ranges and proves \eqref{eq:gate}.
\end{proof}

Theorem~\ref{thm:gate} gives the weaker quantum LMN conjecture of
Gretta and Joshi~\cite[Conjecture~2]{GJ}. They ask for an upper bound of
$2^{-t/(\log s)^{f(d)}}$ up to a constant factor on the corresponding
norm for the conjugate $U\Pi U^\dagger$ of a product projection $\Pi$,
with $s$ the size, $t$ the failure threshold, and $f$ nondecreasing.
Since $U^\dagger$ has the same depth and size as $U$, and untested
qubits can use identity tests, this is the norm of
Theorem~\ref{thm:gate}, and we obtain their bound with $\log s$
replaced by $\log(s+3)$.

\begin{corollary}[Weaker quantum LMN conjecture with a shifted logarithm]\label{cor:gj}
There is a nondecreasing function $f$ such that for every $d\ge0$,
every circuit $U$ of depth at most $d$ with $G$ gates of the form
\eqref{eq:phase}, all tests, and every integer $r\ge1$,
\[
 \norm{M_{\ge r}K_0M_0}\le 2^{-r/(\log(G+3))^{f(d)}} .
\]
\end{corollary}
\begin{proof}
Put $f(-1)=0$ and choose $f(d)\ge\max\{q_d,f(d-1)\}$ successively so
that $(\log 3)^{f(d)-q_d}\ge 1/\kappa_d$. Since $\log 3>1$, this gives
$\ell(G)^{q_d}/\kappa_d\le (\log(G+3))^{f(d)}$. Apply
Theorem~\ref{thm:gate} and $e^{-x}\le2^{-x}$ for $x\ge0$.
\end{proof}

For $G\ge3$ the same bound with $\log G$ follows by increasing $f(d)$,
since $\ell(G)\le2\log G$ and $\log G\ge\log3>1$. The shift matters
at $G=2$.\footnote{Take two cancelling CNOTs on $2r$ qubits, let $M$
count ones, and set $K_0=(\proj{u})^{\otimes 2r}$ with
$\ket u=(\sqrt3\ket0+\ket1)/2$. Keeping just the outcomes of weight
$r$ gives $\norm{M_{\ge r}K_0M_0}^2\ge\binom{2r}{r}(27/256)^r
=\Theta((27/64)^r/\sqrt r)$. Thus even with binary logarithms the
unshifted norm bound $O(2^{-r})$ fails at size two.}
The Fourier assertion of the conjecture follows
from~\cite[Lemma~4.2]{GJ}, which bounds the Fourier tail of the
output bias by four times the maximum squared localization norm.

\section{Fourier concentration and parity}\label{sec:fourier}

\subsection{Pauli and Fourier tails}

Let $\mathcal N$ be the channel from the $n$ input qubits to the
designated output qubit, with the advice fixed and all other outputs
traced out. Its adjoint $\mathcal N^*$ is specified by
$\Tr(O\,\mathcal N(\omega))=\Tr(\mathcal N^*(O)\,\omega)$ for all
operators $\omega$ on the input and $O$ on the output qubit.
For a one-qubit projection $\Pi$ let $\Xop_\Pi=\mathcal N^*(\Pi)$ be
the effective measurement on the input. Use the Pauli basis
$\mathcal P_n=\{\id,X,Y,Z\}^{\otimes n}$ and set
\[
 \widehat \Xop_\Pi(P)=2^{-n}\Tr(P^\dagger \Xop_\Pi),
 \qquad P\in\mathcal P_n.
\]
The weight $\wt(P)$ counts nonidentity factors.

\begin{theorem}[Pauli and Fourier tails]\label{thm:pauli}
For every $d\ge1$ there is a constant $c_d>0$ such that for every
$\QAC$ circuit of depth at most $d$ with $G$ Toffoli gates and
arbitrary input-independent advice, every one-qubit projection $\Pi$,
and every $k\ge1$,
\begin{equation}\label{eq:pauli}
 \sum_{\wt(P)\ge k}|\widehat \Xop_\Pi(P)|^2
 \le \exp\!\left(-\frac{c_d k}{\ell(G)^{q_{d-1}}}\right).
\end{equation}
In particular \eqref{eq:introfourier} holds.
\end{theorem}

\begin{proof}
Purify the advice by adjoining an idle register and write the
resulting vector as $\ket{\alpha}$. Following the Bell-pair reduction
in~\cite[Proposition~7.3]{GMV}, pair each input qubit with a fresh
reference qubit to form a single site, and let
$\ket{\Phi}=(\ket{00}+\ket{11})/\sqrt2$. Tensoring the circuit with
the identity on the references preserves \eqref{eq:phase}. Let the
input tests be the Bell projections $\proj{\Phi}$ on the $n$ pairs
and the identity on all other sites, so that $M$ counts the pairs
that fail the Bell test. Let the output test be $\Pi$ on the measured
site and the identity elsewhere. Then $D_0=\Pi$ and
$K_0=U^\dagger\Pi U$,
with identities on all unmentioned systems understood. The vector
$v=\ket{\Phi}^{\otimes n}\otimes\ket{\alpha}$ lies in $\ran M_0$.

For $P\in\mathcal P_n$ let $v_P$ be obtained from $v$ by applying
$P$ to the input halves. These vectors are orthonormal and
$Mv_P=\wt(P)v_P$, since the three nonidentity Paulis send
$\ket{\Phi}$ to Bell states orthogonal to it and to each other. For a
one-qubit operator $O$ we have
$\langle\Phi|(O\otimes\id)|\Phi\rangle=\Tr(O)/2$, and therefore
\[
 \langle v_P,K_0v\rangle
 =2^{-n}\Tr\bigl(P^\dagger(\id\otimes\bra\alpha)
       U^\dagger \Pi U(\id\otimes\ket\alpha)\bigr)=\widehat \Xop_\Pi(P).
\]
The trace on the right is over the input, with reference identities
suppressed. Thus Bessel's inequality gives
\begin{equation}\label{eq:bessel}
 \sum_{\wt(P)\ge k}|\widehat \Xop_\Pi(P)|^2\le\norm{M_{\ge k}K_0v}^2 .
\end{equation}
Since $\Pi$ is a product test supported on one site,
\eqref{eq:remove} with $b=1$ and Theorem~\ref{thm:gate} at depth
$d-1$ bound the norm on the right by
$36\exp(-\kappa_{d-1} k/\ell(G)^{q_{d-1}})$. The prefix uses at most
$G$ gates. By \eqref{eq:half} the same norm is at most $1/2$.
For $x\ge0$, taking the weighted geometric mean of $1/2$ and
$36e^{-x}$ with weight $1/7$ on the latter gives
$\min(1/2,36e^{-x})\le e^{-x/7}$. Hence
\begin{equation}\label{eq:normtail}
 \norm{M_{\ge k}K_0v}\le
 \exp\!\left(-\frac{c_d k}{\ell(G)^{q_{d-1}}}\right),
 \qquad c_d=\kappa_{d-1}/7 .
\end{equation}
Together with \eqref{eq:bessel} this proves \eqref{eq:pauli}, with a
factor of two to spare in the exponent.

Finally, for $\Pi=\proj1$ we have $p(x)=\bra{x}\Xop_\Pi\ket{x}$. If
$Z_S$ acts as $Z$ on $S$ and as the identity elsewhere, then
\[
 \widehat p(S)=2^{-n}\sum_x(-1)^{\sum_{i\in S}x_i}p(x)
              =\widehat \Xop_\Pi(Z_S).
\]
Retaining these coefficients in \eqref{eq:pauli} proves the Fourier
bound.
\end{proof}

\paragraph{The Choi matrix.}
Let $\Phi_{\mathcal N}=\sum_{x,y}\ket{x}\!\bra{y}\otimes
\mathcal N(\ket{x}\!\bra{y})$ be the unnormalized Choi matrix.
For $P\in\mathcal P_n\setminus\{\id\}$ and $Q\in\{X,Y,Z\}$, put
$\Pi_Q=(\id-Q)/2$. Since $P^{\mathsf T}=\pm P$ and
$\mathcal N^*(\id)=\id$,
\[
 |\widehat\Phi_{\mathcal N}(P\otimes Q)|
 =2^{-n-1}|\Tr(P^{\mathsf T}\mathcal N^*(Q))|
 =|\widehat\Xop_{\Pi_Q}(P)|.
\]
The coefficients with $P\ne\id$ and $Q=\id$ vanish. Thus for integers
$k\ge1$, putting $q=q_{d-1}$, Theorem~\ref{thm:pauli} gives
\[
 \sum_{\substack{R\in\mathcal P_{n+1}\\\wt(R)>k}}|\widehat\Phi_{\mathcal N}(R)|^2
 \le 3\exp\!\left(-\frac{c_d k}{\ell(G)^q}\right)
 \le \operatorname{poly}(G+1)\,2^{-\Omega_d(k^{1/(q+1)})}.
\]
For the last inequality, if $k\ge\ell(G)^{q+1}$ then
$k/\ell(G)^q\ge k^{1/(q+1)}$. Otherwise $k^{1/(q+1)}<\ell(G)$
and the polynomial prefactor suffices. The exponent $1/(q+1)$ equals
the $1/d$ of~\cite[Conjecture~1]{NPVY} precisely for $d=1,2$.

\subsection{Parity}

\begin{proof}[Proof of Theorem~\ref{thm:parity} and
Corollary~\ref{cor:gates}]
For $n\ge1$ the success probability is $1/2-\widehat p([n])$, because
$\sum_x(-1)^{x_1+\cdots+x_n}=0$. Use the proof of
Theorem~\ref{thm:pauli} with $\Pi=\proj1$. The coefficient
$\widehat p([n])=\widehat\Xop_\Pi(Z_{[n]})$ has weight $n$, so
\eqref{eq:bessel} and \eqref{eq:normtail} at $k=n$ give
\[
 |\widehat p([n])|\le\norm{M_{\ge n}K_0v}
 \le \exp\!\left(-c_d n/\ell(G)^{q_{d-1}}\right).
\]
This is \eqref{eq:parity}. If the success
probability is at least $1/2+\eta$, then $\eta\le|\widehat p([n])|$,
so $\ell(G)^{q_{d-1}}\ge c_dn/\log(1/\eta)$. For $d\ge2$ this is
Corollary~\ref{cor:gates}.
\end{proof}

At depth two the gate count plays no role. The qualitative
$e^{-\Omega(n)}$ bound follows also from Kintali~\cite[Section~3 and
Theorem~11]{KinSep}. Prepend an empty layer, taking each input as a
singleton source and all advice as one input-independent resource.
Expanding the last layer by Lemma~\ref{lem:remove} leaves product tests
on the first actual layer. Each test factors over Kintali's ports, and
the total coefficient mass is at most $36$. We give a direct proof
with an explicit rate.

\begin{proposition}[Depth two]\label{prop:depth2}
Every $\QAC$ circuit of depth at most two, with any number of Toffoli
gates and arbitrary advice, satisfies for uniform $x\in\{0,1\}^n$
\[
 \Pr\bigl[\text{the output equals }\Par_n(x)\bigr]\ \le\
 \frac12+\Bigl(\frac34\Bigr)^{n/70}.
\]
\end{proposition}
\begin{proof}
Use the setup of the proof of Theorem~\ref{thm:pauli} with
$\Pi=\proj1$, and pad the circuit to depth two. As in the proof of
Theorem~\ref{thm:parity}, the advantage is at most
$\norm{M_{\ge n}K_0v}\le\norm{M_{\ge n}K_0M_0}$. By \eqref{eq:remove}
with $b=1$, the operator $K_0=U^\dagger\Pi U$ is a combination of
operators $V^\dagger\Pi'V$, where $V$ is the depth-one prefix and
$\Pi'$ is a product test, with coefficients of total modulus at most
$36$. Fix one of these operators. At threshold $n$ every Bell test must
fail, so $M_{\ge n}$, like $M_0$ and $V^\dagger\Pi'V$, factors over the
blocks of Lemma~\ref{lem:one}. A block containing $m\ge1$ Bell pairs
contributes at most $\min\{1/2,9(3/4)^{m/2}\}\le (3/4)^{m/10}$ to the
operator norm by~\eqref{eq:half} and Corollary~\ref{cor:all}, taking a
geometric mean with weight $1/5$ on the second bound. The other blocks
contribute at most one. Multiplying over the blocks and summing the
expansion gives $\norm{M_{\ge n}K_0M_0}\le36(3/4)^{n/10}$. Combining
this with~\eqref{eq:half} as in~\eqref{eq:normtail} gives
$(3/4)^{n/70}$.
\end{proof}

\subsection{Depth}

We have not tracked the dependence of the constants in
Theorem~\ref{thm:parity} on the depth. The uniform width bound of
Theorem~\ref{thm:width} gives the following tradeoff.

\begin{proposition}[Size--depth tradeoff, uniform in the
depth]\label{prop:tradeoff}
Let $C_0$ and $N_0$ be the constants of Theorem~\ref{thm:width}.
Suppose that a $\QAC$ circuit of depth $d\ge2$ with $G$ Toffoli gates
and arbitrary advice outputs $\Par_n(x)$ with probability at least
$1/2+\eta$ for uniform $x\in\{0,1\}^n$, where $0<\eta\le1/2$ and
$n\ge N_0$. Put $N=n+1+(G+1)^d$ and $L=\log(10N)$. Then
\begin{equation}\label{eq:tradeoff}
 n\le C_0^{2^{d-1}-1}L^{q_{d-1}}\bigl(3L^2+\log(36/\eta)\bigr).
\end{equation}
\end{proposition}
\begin{proof}
Use the setup of the proof of Theorem~\ref{thm:pauli} with
$\Pi=\proj1$. Keep the input pairs and the measured site separate, and
merge the remaining sites according to gate incidence, as before
Lemma~\ref{lem:hash}. This leaves at most $N$ sites, and we pad with
idle sites to exactly $N$. By \eqref{eq:bessel} at $k=n$, the
expansion \eqref{eq:remove} of the last layer, and
Theorem~\ref{thm:width} at depth $d-1$,
\[
 \eta\le|\widehat p([n])|\le\norm{M_{\ge n}K_0v}
 \le36\,\loc_{d-1,N}(n)\le36\exp(3L^2-n/H_{d-1}),
\]
where $H_{d-1}=C_0^{2^{d-1}-1}L^{q_{d-1}}$. Rearranging gives
\eqref{eq:tradeoff}.
\end{proof}

\begin{proof}[Proof of Theorem~\ref{thm:depth}]
The assertion is trivial for bounded $n$, so let $n$ be large in terms
of $\beta$ and $\eta$. We may assume $2\le d\le\log_2\log n$.
Larger depths already satisfy the bound, and a circuit of depth $d<2$
is also a circuit of depth two, which changes only the additive
constant. Since
$G\le\exp(\beta(\log n)^\beta)$, the number $N=n+1+(G+1)^d$ satisfies
$L=\log(10N)=O_\beta(d(\log n)^\beta)$, and therefore
$\log L=O_\beta(\log\log n)$. Taking logarithms in
\eqref{eq:tradeoff} and using $q_{d-1}=O(2^d)$ gives
\[
 \log n\le 2^{d-1}\log C_0+q_{d-1}\log L+
             \log\bigl(3L^2+\log(36/\eta)\bigr)
       =O_{\beta,\eta}(2^d\log\log n).
\]
Taking base-two logarithms gives the assertion. This use of the
uniform bound avoids any dependence on the fixed-depth constants
in Theorem~\ref{thm:gate}.
\end{proof}

\subsection{Learning}

\begin{corollary}[Learning from classical examples]\label{cor:learn}
Fix $d\ge1$. Let $p$ be the probability of output one of a $\QAC$
circuit of depth at most $d$ with at most $G$ Toffoli gates and
arbitrary advice, and let $\eps,\delta\in(0,1)$. Put
\[
 k=\bigl\lceil\ell(G)^{q_{d-1}}\log(2/\eps)/c_d\bigr\rceil ,
 \qquad \cless nk=\sum_{j<k}\binom nj\le(n+1)^k .
\]
From $O\bigl((\cless nk/\eps)\log(2\cless nk/\delta)\bigr)$
independent examples $(x,Y)$, where $x\in\{0,1\}^n$ is uniform and $Y$
is the observed output bit, one can compute in time polynomial in $n$
and the number of examples a function
$\widetilde p\colon\{0,1\}^n\to[0,1]$ that satisfies
$\E_x|\widetilde p(x)-p(x)|^2\le\eps$ with probability at least
$1-\delta$. For fixed $a,b>0$ and fixed $\delta$, if $G\le n^a$ and
$\eps\ge n^{-b}$ then the number of examples and the time are
$n^{O_{d,a,b,\delta}((\log n)^{q_{d-1}+1})}$.
\end{corollary}
\begin{proof}
There are $\cless nk$ coefficients $\widehat p(S)$ with $|S|<k$.
Estimate each by the sample average of
$Y(-1)^{\sum_{i\in S}x_i}$, whose expectation is $\widehat p(S)$.
Hoeffding's inequality and a union bound give simultaneous accuracy
$\sqrt{\eps/(2\cless nk)}$ with probability $1-\delta$ from the
stated number of examples. Let $\widetilde p$ be the function with
these estimated coefficients, clipped to $[0,1]$. By Parseval's
identity the estimation error contributes at most $\eps/2$ to the
mean squared error, and by \eqref{eq:introfourier} and the choice of
$k$ the coefficients with $|S|\ge k$ contribute at most $\eps/2$.
Clipping to $[0,1]$ can only improve the result. This is the usual
low-degree learning argument~\cite{LMN} applied to a stochastic
output, as in~\cite[Proposition~7.5]{GMV}.
\end{proof}

\subsection{Coherent indexing at polynomial width}\label{sec:qram}

The width bound also holds if a layer can read an addressed data bit
coherently, as in~\cite[Proposition~7.9 and Corollary~7.10]{GMV}
and~\cite[Theorem~7.1 and Corollary~7.2]{GJ}. An \emph{indexing gate} acts on disjoint
address, data, and target registers. On a basis input with address $j$
and data $x=(x_0,\ldots,x_{w-1})$ it adds $x_j$ modulo two to the
target, and unused addresses act trivially. It equals
\begin{equation}\label{eq:index}
 \id-2\sum_{j=0}^{w-1}
 (\proj j)_{\rm addr}\otimes(\proj1)_{x_j}\otimes(\proj{-})_{\rm target},
\end{equation}
with identity factors elsewhere. Each address projector is a product
of computational-basis projections, so \eqref{eq:index} is a sum of
$1+w$ tensor products of one-qubit projections, with coefficients of
total modulus $1+2w$.

Let $\loc^{\mathrm{idx}}_{d,N}(r)$ denote the supremum defining
$\loc_{d,N}(r)$ with disjoint Toffoli and indexing gates allowed in
each layer. Each site consists of one qubit and an optional idle
reference system, and the local tests may act on the whole site. Sites
are not merged in this model. We measure a circuit by its width $N$,
the number of its qubits, because the expansion \eqref{eq:index}
depends on the number of data bits in a single query.

\begin{proposition}[Coherent indexing]\label{prop:qram}
The following hold for circuits of Toffoli and indexing gates on $N$
qubits, of which $n$ carry the input and the others carry an arbitrary
advice state.
\begin{enumerate}[label=\textup{(\roman*)},leftmargin=2.4em,itemsep=2pt,topsep=4pt]
\item Theorem~\ref{thm:width} holds for
$\loc^{\mathrm{idx}}_{d,N}(r)$, with adjusted absolute constants $C_0$
and $N_0$.
\item Fix $d\ge1$ and $0<\eta\le1/2$. If a circuit of depth $d$
outputs $\Par_n(x)$ with probability at least $1/2+\eta$ for uniform
$x\in\{0,1\}^n$, then
$N\ge\exp(\Omega_{d,\eta}(n^{1/(q_{d-1}+1)}))$.
\item Fix $\beta\ge1$ and $0<\eta\le1/2$. If $n\ge3$, $N\le n^\beta$ and a
circuit outputs $\Par_n(x)$ with probability at least $1/2+\eta$ for
uniform $x\in\{0,1\}^n$, then its depth is at least
$\log_2\log n-\log_2\log\log n-O_{\beta,\eta}(1)$.
\end{enumerate}
\end{proposition}
\begin{proof}
\emph{Part (i).} We indicate the changes in
Section~\ref{sec:circuit}. An indexing gate is its own inverse, and
conjugation by one-site unitaries preserves the form of the expansion
\eqref{eq:index}. In the proof of Lemma~\ref{lem:remove}, expanding an
indexing gate and its adjoint by \eqref{eq:index} costs at most
$(1+2N)^2$ in place of $9$. Outside the support of the test, the two
local factors that come from the same gate are commuting projections,
so their product is again an orthogonal projection. On the support
each local factor is a contraction, as before. Thus \eqref{eq:remove}
holds with $(4(1+2N)^2)^b$ in place of $36^b$, and \eqref{eq:bin}
with $(4N(1+2N)^2)^b$ in place of $(36N)^b$. The logarithm of this
factor is still $O(bL)$, which is all that the proof of
Lemma~\ref{lem:mom} uses. In the proof of Lemma~\ref{lem:one}, the
same expansion bounds the weighted norm on a block by $(1+2N)^2$ in
place of $9$, since each term has at most three projections per site,
and \eqref{eq:block} still holds for large $N$ because
$2(1+2N)^4(3/4)^{r_0}\le1/N$. The proof of Theorem~\ref{thm:width}
uses the gates only through Lemmas~\ref{lem:one}
and~\ref{lem:remove}, so the induction goes through.

\emph{Part (ii).} For $d=1$, Corollary~\ref{cor:all} gives
$\loc^{\mathrm{idx}}_{0,N}(r)\le2^{-r/2}$. For $d\ge2$, apply the
tensor-power argument of Lemma~\ref{lem:tensor} to part~(i) at depth
$d-1$. In either case there is a constant
$\kappa>0$, depending only on $d$, with
$\loc^{\mathrm{idx}}_{d-1,N}(r)\le\exp(-\kappa r/\ell(N)^{q_{d-1}})$
for all $N,r\ge1$. Use the setup of the proof of
Theorem~\ref{thm:pauli} with $\Pi=\proj1$. The reference qubits of the
Bell pairs and the purification of the advice are idle reference
systems, so the number of sites is still $N$. The measured qubit meets
at most one gate of the last layer. Expanding that gate and its
adjoint as in (i) writes $K_0=U^\dagger\Pi U$ as a combination of
conjugates of product tests by the depth-$(d-1)$ prefix, with
coefficients of total modulus at most $4(1+2N)^2$. By
\eqref{eq:bessel} at $k=n$,
\[
 \eta\le\norm{M_{\ge n}K_0v}\le
 4(1+2N)^2\exp\!\left(-\frac{\kappa n}{\ell(N)^{q_{d-1}}}\right),
\]
so
$\kappa n\le\ell(N)^{q_{d-1}}\bigl(\log(4/\eta)+2\log(1+2N)\bigr)
=O_\eta(\ell(N)^{q_{d-1}+1})$. The polynomial prefactor is the reason
for the exponent $q_{d-1}+1$ in place of $q_{d-1}$. Applying
Lemma~\ref{lem:tensor} at depth $d$ instead would give only the
exponent $q_d\ge q_{d-1}+1$.

\emph{Part (iii).} Let $n$ be large in terms of $\beta$ and $\eta$.
By (ii) with $d=1$ the depth $d$ is at least two, and we may suppose
$d\le\log_2\log n$. Since $N\ge n$, we have $N\ge N_0$. Arguing as
in (ii), but with (i) at depth $d-1$ in place of
Lemma~\ref{lem:tensor}, we get
\[
 \eta\le4(1+2N)^2\exp(3L^2-n/H_{d-1}),\qquad
 H_{d-1}=C_0^{2^{d-1}-1}L^{q_{d-1}} .
\]
Here $L=\log(10N)=O_\beta(\log n)$. Taking logarithms as in the proof
of Theorem~\ref{thm:depth} gives
$\log n=O_{\beta,\eta}(2^d\log\log n)$, which is the assertion.
\end{proof}

\section{Dicke states from product inputs}\label{sec:states}

For $0\le k\le n$, write
\[
 \ket{D^n_k}=\binom nk^{-1/2}\sum_{|x|=k}\ket{x}.
\]
Gretta, Gupta, and Joshi showed that preparing $\ket{D^n_k}$ to
trace distance at most $1/(80k)$ for $1\le k\le n/2$ implies fanout
on $k$ qubits~\cite[Theorem~4.14]{GGJ}. They also proved the
converse~\cite[Theorem~1.1]{Dicke} and gave exact $\QAC^0$
preparations for polylogarithmic
\mbox{weights}~\cite[Corollary~1.2]{Dicke}. For $n^\delta\le k\le n/2$
and fixed $\delta>0$, OpenAI~\cite[Corollary~8]{OAI} ruled out this
trace distance at polynomial width, and the symmetric-state bound
of~\cite[Proposition~7.4]{GMV} gives vanishing fidelity.
We show that at fixed depth and with polynomially many gates, the
fidelity vanishes for all superpolylogarithmic weights $k\le n/2$,
answering Grier, Morris, and Vasconcelos~\cite[Open Problem~8.2]{GMV}. Following their
argument for symmetric states~\cite[Proposition~7.4]{GMV}, we test the
output against product states. Gretta, Gupta, and Joshi~\cite[Section~2.2.1]{GGJ}
use two phases, $0$ and $\pi$, at density $k/n$. We vary the phase
over the whole circle and use localization at a maximizing phase to
bound the length of the arc on which the overlap is large. In this section the
initial state is a product. Arbitrary advice would make state
preparation trivial.

\begin{theorem}[Dicke states]\label{thm:dicke}
Let $\rho_{\mathrm{out}}$ be the reduced state on $n$ designated
qubits of a depth-$d$ $\QAC$ circuit with $G$ gates applied to a
product state. Let $0<k<n$ and put $k_*=\min(k,n-k)$. Then
\begin{equation}\label{eq:dicke}
 \bra{D^n_k}\rho_{\mathrm{out}}\ket{D^n_k}
 \le C'_d\sqrt{\frac{\ell(G)^{q_d}\log(k_*+2)}{k_*}} ,
\end{equation}
where $C'_d$ depends only on $d$. In particular, for fixed depth and
polynomially many gates in $n$, the fidelity tends to zero if
$k_*\ge(\log n)^{q_d+\eps}$ for a fixed $\eps>0$, and hence if $k_*$
grows faster than every power of $\log n$.
\end{theorem}

Here the exponent is $q_d$ and not $q_{d-1}$, because the test involves
all $n$ designated qubits and no layer can be removed first.

\begin{proof}
A bit flip on each output allows us to assume $k=k_*\le n/2$.
By convexity it suffices to treat a pure product input $\ket{\xi}$.
Let $\ket{\psi}=U\ket{\xi}$ include the discarded systems and write
$\mathcal F=\bra{D^n_k}\rho_{\mathrm{out}}\ket{D^n_k}
=\norm{(\bra{D^n_k}\otimes\id)\ket\psi}^2$ for the fidelity. For
$\theta\in[0,2\pi)$ set
\[
 \ket{u_\theta}=\sqrt{1-k/n}\,\ket0+e^{\ii\theta}\sqrt{k/n}\,\ket1,
 \qquad
 v(\theta)=(\bra{u_\theta}^{\otimes n}\otimes\id)\ket\psi,\qquad
 g(\theta)=\norm{v(\theta)} .
\]

\paragraph{Step 1: the fidelity as a Fourier coefficient.}
Write $\bin(j)=\binom nj (k/n)^j(1-k/n)^{n-j}$ for the binomial
weights. Then
$\ket{u_\theta}^{\otimes n}
=\sum_j e^{\ii j\theta}\sqrt{\bin(j)}\,\ket{D^n_j}$, and therefore
\[
 v(\theta)=\sum_{j=0}^n e^{-\ii j\theta}\sqrt{\bin(j)}\,
       (\bra{D^n_j}\otimes\id)\ket\psi .
\]
The ratio $\bin(j+1)/\bin(j)=(n-j)k/((j+1)(n-k))$ shows that
$\bin(k)$ is maximal. Stirling's formula gives
$\bin(k)=\Theta((k(1-k/n))^{-1/2})=\Theta(k^{-1/2})$ uniformly for
$1\le k\le n/2$. Extracting the $k$th Fourier coefficient of $v$, and
applying Parseval's identity to the full expansion, gives for uniform
$\theta$
\begin{equation}\label{eq:circle}
 \sqrt{\bin(k)\,\mathcal F}\le \E_\theta\, g(\theta),\qquad
 \E_\theta\, g(\theta)^2
 =\sum_j \bin(j)\norm{(\bra{D^n_j}\otimes\id)\ket\psi}^2
 \le \bin(k) .
\end{equation}

\paragraph{Step 2: localization at the maximizer.}
Choose $\theta_0$ maximizing $g$. If $g(\theta_0)\le(k+2)^{-1/2}$,
then \eqref{eq:circle} already gives $\mathcal F=O(k^{-1/2})$, which
is at most the right side of \eqref{eq:dicke}. Otherwise take the
projection onto $\ket{u_{\theta_0}}$ as the input test on each
designated qubit and the identity elsewhere, so that $M$ counts
mismatches with $u_{\theta_0}$ on the designated qubits and
$\norm{M_0\ket\psi}=g(\theta_0)$. Apply Theorem~\ref{thm:gate} to the
inverse circuit $U^\dagger$ with output test $\proj{\xi}$, which is a
product test. Its conjugate is the rank-one projection $\proj{\psi}$,
so
\[
 g(\theta_0)\norm{M_{\ge r}\ket{\psi}}
 =\norm{M_{\ge r}\proj{\psi}M_0}\le e^{-r/H},
 \qquad H=\max\{1,\ell(G)^{q_d}/\kappa_d\}.
\]
For $r=\lceil 3H\log(k+2)\rceil$ this yields
$\norm{M_{\ge r}\ket{\psi}}\le(k+2)^{-2}$.

\paragraph{Step 3: away from the maximizer.}
Let $\Delta\in[0,\pi]$ be the circular distance from $\theta$ to
$\theta_0$. Since
$|\langle u_{\theta_0}|u_\theta\rangle|^2
=1-4(k/n)(1-k/n)\sin^2(\Delta/2)$, the count $M$ in the state
$\ket{u_\theta}^{\otimes n}$ is binomial with mean
\[
 \mu=4k(1-k/n)\sin^2(\Delta/2)\ge 2 k\Delta^2/\pi^2 .
\]
Split $\ket\psi=M_{<r}\ket\psi+M_{\ge r}\ket\psi$, where
$M_{<r}=\id-M_{\ge r}$. The operator $M_{<r}$ acts on the designated
qubits only, so the partial inner product of $M_{<r}\ket\psi$ with
$\ket{u_\theta}^{\otimes n}$ equals that of $\ket\psi$ with
$M_{<r}\ket{u_\theta}^{\otimes n}$, a vector of norm
$\sqrt{\Pr[M<r]}$. Hence
\[
 g(\theta)\le \sqrt{\Pr[M<r]}+\norm{M_{\ge r}\ket\psi} .
\]
If $\mu\ge8r$, the binomial lower-tail bound gives
$\Pr[M<r]\le e^{-\mu/8}$. Since $\mu/16\ge r/2\ge\log(k+2)$, in that
case
\[
 g(\theta)\le e^{-\mu/16}+(k+2)^{-2}\le 2/(k+2).
\]

\paragraph{Step 4: conclusion.}
The remaining arc $\{\mu<8r\}$ has normalized length
$O(\sqrt{r/k})$. By Cauchy--Schwarz on this arc and
\eqref{eq:circle},
\[
 \sqrt{\bin(k)\,\mathcal F}\le
 O((r/k)^{1/4})\sqrt{\bin(k)}+2/(k+2).
\]
Dividing by $\sqrt{\bin(k)}=\Theta(k^{-1/4})$ and squaring gives
$\mathcal F=O(\sqrt{r/k})$. Since $r=O(H\log(k+2))$ and
$H=O_d(\ell(G)^{q_d})$, this is \eqref{eq:dicke}.
\end{proof}

\section*{AI Disclosure}

Successive Pro versions of GPT-5, and more recently GPT-6 Astra Pro and GPT-6.3 Astra Ultra and Pro (OpenAI), were used to assist in developing and verifying mathematical arguments and refining the exposition. Claude Fable~5.2 (Anthropic) was used for editorial assistance.
The author takes responsibility for the mathematical correctness and other aspects of the paper.

\par\bigskip
\phantomsection

\end{document}